\documentclass[11pt]{article}
\usepackage[margin=1in]{geometry}

\usepackage{enumitem}
\usepackage{tikz}
\usetikzlibrary{arrows.meta,calc}
\usepackage[T1]{fontenc}
\usepackage{microtype}
\usepackage{amsmath}
\usepackage{amssymb}
\usepackage{amsthm}
\usepackage{aliascnt}
\usepackage{mathtools}
\usepackage{graphicx}
\usepackage{booktabs}
\usepackage{xcolor}
\usepackage{hyperref}
\usepackage[nameinlink,capitalize,noabbrev]{cleveref}

\ifdefined\VenueMode
\else
  \hypersetup{
    colorlinks=true,
    citecolor=blue,
    linkcolor=blue,
    urlcolor=blue
  }
\fi

\graphicspath{{figures/}}
\allowdisplaybreaks

\newcommand{\R}{\mathbb{R}}

\newcommand{\E}{\mathbb{E}}
\newcommand{\norm}[1]{\left\lVert #1 \right\rVert}

\DeclareMathOperator{\diag}{diag}

\theoremstyle{plain}
\newtheorem{theorem}{Theorem}[section]
\newaliascnt{lemma}{theorem}
\newtheorem{lemma}[lemma]{Lemma}
\aliascntresetthe{lemma}
\newaliascnt{proposition}{theorem}
\newtheorem{proposition}[proposition]{Proposition}
\aliascntresetthe{proposition}
\newaliascnt{corollary}{theorem}
\newtheorem{corollary}[corollary]{Corollary}
\aliascntresetthe{corollary}
\newaliascnt{conjecture}{theorem}

\aliascntresetthe{conjecture}

\theoremstyle{definition}
\newaliascnt{definition}{theorem}

\aliascntresetthe{definition}
\newaliascnt{assumption}{theorem}

\aliascntresetthe{assumption}
\newaliascnt{example}{theorem}

\aliascntresetthe{example}

\theoremstyle{remark}
\newaliascnt{remark}{theorem}

\aliascntresetthe{remark}

\newcommand{\eps}{\varepsilon}

\newcommand{\F}{\mathcal{F}}
\newcommand{\V}{\mathcal{V}}
\newcommand{\ind}{\mathbf{1}}
\newcommand{\wt}{\omega}
\newcommand{\cldepth}{\mathcal D_d}
\DeclareMathOperator{\conv}{conv}
\definecolor{ink}{HTML}{24374A}
\definecolor{sea}{HTML}{006C70}
\definecolor{rust}{HTML}{A44320}
\definecolor{mist}{HTML}{E0F0EE}

\newcommand{\PaperTitle}{The Sharp Exponent in the Second Selection Lemma}
\newcommand{\AuthorCao}{Yang Cao}
\newcommand{\AuthorQi}{Haoran Qi}
\newcommand{\AuthorWang}{Hanzhi Wang}
\newcommand{\PaperAuthors}{\AuthorCao\thanks{\texttt{yangcao@psu.edu}. Pennsylvania State University.} \and \AuthorQi\thanks{Jilin University.} \and \AuthorWang\thanks{Tsinghua University.}}
\newcommand{\PaperPdfAuthors}{\AuthorCao, \AuthorQi, \AuthorWang}
\newcommand{\PaperDate}{}

\newif\ifPaperPrintReferences
\PaperPrintReferencestrue

\title{\PaperTitle}
\author{\PaperAuthors}
\date{\PaperDate}
\hypersetup{pdftitle={\PaperTitle},pdfauthor={\PaperPdfAuthors}}

\providecommand{\PaperMakeTitle}{\maketitle}
\providecommand{\PaperPrintBibliography}{\ifPaperPrintReferences
    \bibliographystyle{alpha}
    \bibliography{references}
  \fi}
\providecommand{\PaperEndMatter}{}

\begin{document}

\PaperMakeTitle

\begin{abstract}
Fix $d\ge2$ and choose an $\eps$-fraction of the $d$-simplices spanned
by $n$ points in general position in $\R^d$. We prove that
$\Omega_d(\eps^{d+1}n^{d+1})$ of the chosen simplices share an interior
point. The exponent $d+1$ is sharp even when the points are in convex
position and boundaries count.

\end{abstract}

\clearpage

\section{Introduction}\label{sec:intro}

Choose $m$ triangles among those spanned by $n$ points in the plane,
no three collinear. How many of the chosen triangles must overlap somewhere?
Counting at the vertices gives a point in at least $3m/n$ closed triangles.
For $n\le m\le n^{5/2}$ this estimate has the right order in the worst case.
Above $n^{5/2}$ the answer grows cubically in $m$. Some point lies in the
interiors of $\Omega(m^3/n^6)$ chosen triangles, and we give examples
where even counting the boundary gives only $O(m^3/n^6)$ hits in this range.

The \emph{second selection lemma} concerns this question in $\R^d$.
Fix $d\ge2$, put $q\coloneqq d+1$, and let $S$ consist of $n\ge q$ points in
general position, meaning that every $q$ are affinely independent.
Choose $\F\subseteq\binom Sq$ of size $m>0$ and put $\eps\coloneqq m/\binom nq$.
We identify each member of $\F$ with its convex hull. The \emph{open depth}
at $z$ counts members containing $z$ in their interiors. The \emph{closed depth}
also counts those whose boundary contains $z$. Without full dimension, open
depth can vanish everywhere. We use $O_d,\Omega_d,\Theta_d,\lesssim_d,\asymp_d$ for bounds up to
positive factors depending only on $d$.

\begin{theorem}\label{thm:main}
Some point of $\R^d$ has open depth at least
\begin{align*}
 c_d\frac{m^q}{n^{q(q-1)}}\asymp_d \eps^{d+1}n^{d+1},
\end{align*}
where $c_d>0$ depends only on $d$.
\end{theorem}

Thus the point meets an $\Omega_d(\eps^d)$ fraction of the \emph{chosen}
simplices. For the converse let $\cldepth(n,m)$ be the minimum over $S,\F$ of the
maximum closed depth. The points are in \emph{convex position} if every
one is a vertex of their convex hull.

\begin{theorem}\label{thm:closed}
For $1\le m\le\binom nq$,
\begin{align}\label{eq:closed}
 \cldepth(n,m)=\Theta_d\left(1+\frac mn+\frac{m^q}{n^{q(q-1)}}\right).
\end{align}
The same estimate holds if the minimum is restricted to point sets in convex position.
\end{theorem}

The first two terms follow from nonemptiness and the $qm$ vertex incidences.
The third follows from \cref{thm:main}, which we deduce from a product
theorem in \cref{sec:products}. We give the matching construction in
\cref{sec:construction} and explain both arguments in \cref{sec:idea}. The last two terms in \eqref{eq:closed} coincide at
$m=n^{q-1/(q-1)}$. For open depth, \cref{prop:interiors} gives the
same formula in the plane by an angle count. For $d\ge3$ it gives
examples with disjoint interiors even as $m/n\to\infty$.

\paragraph{The selection exponent.}
Alon, B\'ar\'any, F\"uredi and Kleitman~\cite[Section~5]{ABFK92}
and later Rubin~\cite[p.~2]{Rubin24} ask for the smallest exponent $\beta_d$ for which
one point always lies in $\Omega_d(\eps^{\beta_d}\binom nq)$ chosen simplices.

The argument of Alon et al.~\cite[Theorem~2.1]{ABFK92} gives
$\beta_d\le(4d+1)^{d+1}$ (see Rubin~\cite[Theorem~1.2]{Rubin24}).
Blagojevi\'c, Matschke and Ziegler~\cite[Corollary~2.7]{BMZ15} lowered
the exponent to $(2d+2)^{d+1}$ for closed simplices, and to
$(d+1)^{d+1}$ when $d+2>4$ is prime. For $d\ge3$,
Rubin~\cite[Theorem~1.4]{Rubin24} proved
$\beta_d\le(d^4+d)(d+1)+\delta$ for every fixed $\delta>0$, counting
interiors. For $d=3$ the last two bounds are $256$ and $336+\delta$.

We show that
\begin{align*}
 \beta_d=d+1\qquad(d\ge2),
\end{align*}
for open and for closed depth. The upper bound on $\beta_d$ is
\cref{thm:main}. For the lower bound let $\eps$ tend to zero and take
$n\ge \eps^{-(q-1)}$ and $m=\lceil\eps\binom nq\rceil$.
Then $m/n=O_d(\eps^q n^q)$, so \eqref{eq:closed} gives examples with
maximum closed depth $O_d(\eps^q n^q)$.

Rubin~\cite[Corollary~3.3]{Rubin24} partitions the points into $r$ parts so that all but an
$O_d(r^{-1/(d^4+d)})$ fraction of the $(d+1)$-tuples lie in products of
parts whose simplices share an interior point. For the exceptions to be
fewer than half of the chosen simplices, it suffices to
take $r$ of order $\eps^{-(d^4+d)}$. The remaining chosen simplices are spread over up to
$r^{d+1}$ products, and averaging over the products costs this whole factor.
We count changes of coordinates instead of products. The difficulty is
that the chosen simplices can be arbitrarily flat, in many different ways.
One change of coordinates can give many of them bounded shape at once,
and then boundedly many products contain these simplices. If the
simplices, projected along a suitable direction, have facets of comparable
volumes, we show that $O_d(\eps^{-d})$ changes of coordinates serve half
of the family. One of them therefore handles an $\Omega_d(\eps^d)$ fraction of
the chosen simplices, and a constant fraction of those share a point.
The exponent $d$ appears because each simplex gives $d+1$ points in a
$d$-dimensional space, each determined by only $d$ of its vertices.
\Cref{sec:idea} explains this case and reduces the general one to it.
\Cref{sec:more} describes the losses in the earlier arguments in more detail.

In the plane the cubic dependence on $m$ was known up to logarithms. Up to
constant factors, the numbers of interior hits guaranteed by Aronov et
al.~\cite{ACEGSW91}, by Nivasch and Sharir~\cite[Eq.~(2)]{NS09} and by
\cref{thm:main} are, in this order,
\begin{align*}
 \frac{m^3}{n^6\log^5 n},\qquad
 \frac{m^3}{n^6\log^2 n},\qquad
 \frac{m^3}{n^6}.
\end{align*}
Eppstein~\cite{Epp93} had claimed the second bound, and Nivasch and
Sharir corrected the proof. They also asked about removing the
logarithms~\cite[Section~3]{NS09}.

Bukh, Matou\v{s}ek and Nivasch~\cite[Theorem~1.7]{BMN11} constructed
$m$ triangles with maximum depth $O(m^2/(n^3\log(n^3/m)))$ for square
$n$ and $n^{5/2}\log n\le m\le\binom n3$. Our examples give
$O(m^3/n^6)$ throughout this range.

Rubin~\cite[Section~5.3, question~3]{Rubin24} also asks for examples
of open depth $O_d(\eps^d n^{d+1})$ for every $\eps\ge1/n$.
With the same rounding of $m$, \cref{thm:closed} gives this when
$n\eps^{d-1}\ge1$, since then $m/n=O_d(\eps^d n^{d+1})$.
This covers the full range for $d=2$. For $d\ge3$ the calculation
leaves $1/n\le\eps<n^{-1/(d-1)}$ untreated.

To meet the interiors of all but a $\delta$-fraction of the simplices
spanned by $S$, the worst case over $n$ and $S$ requires
$\Theta_d(\delta^{-d})$ points for $0<\delta\le1/2$ (\cref{cor:cover}).

Another application goes back to B\'ar\'any, F\"uredi and
Lov\'asz~\cite{BFL90}, who used planar selection to count halving planes
in space (see also Rubin~\cite[p.~2]{Rubin24}). In $\R^D$ a
\emph{halving hyperplane} passes through $D$ of the points and leaves at
most $\lceil(n-D)/2\rceil$ in either open halfspace. A \emph{$k$-set}
is a subset of $k$ points cut out by an open halfspace.

\pagebreak[3]
\begin{corollary}\label{cor:halving}
For fixed $D\ge4$, any $n$ points in $\R^D$ with every set of at most $D+1$ affinely independent
determine $O_D(n^{D-1/D})$ halving hyperplanes. For
$0\le k\le(n-D)/2$ the number of $k$-sets is
\begin{align*}
 O_D\big(n^{\lfloor D/2\rfloor}(k+1)^{\lceil D/2\rceil-1/D}\big).
\end{align*}
\end{corollary}

We deduce this in \cref{sec:products} from \cref{thm:main} and two known
implications, both stated by Rubin~\cite[Theorem~1.3 and the discussion following it]{Rubin24}.

In dimension four this improves Sharir's saving of $1/18$~\cite{Sharir11}
to $1/4$. For $D\ge5$,
Rubin~\cite[Theorem~1.5]{Rubin24} obtained
$1/(D(D-1)^4+D(D-1))-\delta$ for any fixed $\delta>0$.

The optimal selection exponent still leaves a gap for halving hyperplanes,
since T\'oth's examples~\cite[Theorem~3]{Tot01} give $n^{D-1}e^{\Omega(\sqrt{\log n})}$.

\section{Technical overview}\label{sec:idea}

To prove \cref{thm:main}, color the points with $q=d+1$ colors so that a
constant fraction of $\F$ has one vertex of each color, and keep these
simplices. Lift each point $x$ to the column $(x,1)\in\R^q$. More generally,
we consider $q$ finite classes of columns in $\R^q$, one class per color, in
which any at most $q$ columns are linearly independent. We call the columns
\emph{labels}. A \emph{tuple} $X$ is a $q\times q$ matrix
choosing one label per color. The weights $\wt(X)\in[0,1]$ of the $A$ tuples
have sum $m=A\rho$, and tuples of positive weight are called \emph{targets}.
For \cref{thm:main} the kept simplices have weight one and all other
tuples weight zero.

We look for a \emph{good box}, a product of label sets on which one vector
$z$ satisfies $X^{-1}z>0$ for every tuple, including those of weight zero.
For simplices the entries of $X^{-1}z$ sum to the last coordinate of $z$.
Dividing by it gives positive barycentric coordinates for the same point in
every simplex of the box. We prove in \cref{thm:product} that some good box has
weight $\gtrsim_q A\rho^q$. Since $A\le n^q$ and $m\gtrsim_d|\F|$, this is the
desired depth,
\begin{align*}
 A\rho^q=\frac{m^q}{A^{q-1}}\gtrsim_d\frac{|\F|^q}{n^{q(q-1)}} .
\end{align*}
Throughout this overview, $\lesssim$ and $\asymp$ hide positive factors
depending only on $q$.

\paragraph{How a good box arises.}
By a \emph{coordinate system} we mean one invertible linear map on
$\R^q$ applied to every label, together with a positive scalar factor on
each individual label. Neither operation affects whether a box is good.
Suppose that in one coordinate system the matrices $B$ of a family of
tuples satisfy
\begin{align*}
 \max_{i,j}|B_{ij}|\lesssim1,\qquad |\det B|\gtrsim1 .
\end{align*}
Partition the bounded range of each column into small cubes. If $B$ has
its columns in the same cubes as a member $B_0$ of the family, then
\begin{align*}
 B^{-1}(B_0\ind)\approx\ind>0 .
\end{align*}
This holds for every such $B$, including a \emph{recombination}, which
takes its columns from different members of the family. Hence each
product of cubes meeting the family gives a good box with the common
vector $B_0\ind$. There are boundedly many products, so one of them
captures a constant fraction of the family's weight (\cref{sec:cubes}).

\paragraph{Where the exponent comes from.}
It remains to count coordinate systems. If $K$ of them suffice for half
of the total weight, one of them handles weight $\gtrsim A\rho/K$. We
therefore want $K\lesssim\rho^{-d}$. Our coordinate systems will come from
cubes in a $d$-dimensional space. There a tuple is represented by $q$
points, each determined by $d$ of its labels. The cubes account for
disjoint sets of these points, each of probability $\gtrsim\rho^d$ for
independent uniform labels, so that
\begin{align*}
 K\lesssim(1/\rho)^d,\qquad
 \frac{A\rho}{K}\gtrsim A\rho^{d+1}=A\rho^q .
\end{align*}
The threshold $\rho^d$ is natural. The tuples of positive weight may
form only a $\rho$ fraction of all tuples. To be sure that the cubes handle
most of them, we ask that they fail for at most a small multiple of $\rho$
of all tuples.

\Cref{sec:ovstable} carries out this plan when the projections of the
labels along one direction have comparable volumes. \Cref{sec:ovmerge}
reduces the general case to this one, up to one comparison that we prove
in \cref{sec:ovline}. \Cref{sec:ovsharp} explains the matching
construction.

\subsection{The case of bounded shape}\label{sec:ovstable}

\paragraph{A simplex for each tuple.}
We first turn labels into hyperplanes. Fix $v\in\R^q$ outside the span
of any $d$ labels. In the $d$-dimensional \emph{dual chart}
\begin{align*}
 \mathcal A\coloneqq\{p\in(\R^q)^*:p(v)=-1\}
\end{align*}
the label $X_i$ defines the hyperplane
$H_i\coloneqq\{p\in\mathcal A:p(X_i)=0\}$. A tuple gives $q$ hyperplanes.
Omitting $H_i$ leaves $d$ of them, which meet in one point $p_i$
(\cref{sec:dual}). Thus $p_1,\ldots,p_q$ are the vertices of a simplex
bounded by $H_1,\ldots,H_q$. For $d=2$ it is the triangle cut out by
three lines.

Identify $\R^q/\langle v\rangle$ with $\R^d$, and let $D_i(X)$ be the
absolute determinant of the $d$ projected columns other than $X_i$.
In this subsection we suppose that $D_i(X)\asymp1$ for all $i$ and $X$,
after positive rescalings of the labels. The projected columns are then
bounded in suitable coordinates, and any $d$ of them from distinct
colors have a bounded inverse. By Cramer's rule,
\begin{align*}
 p_j(X_i)=0\quad(j\ne i),\qquad
 |p_i(X_i)|=\frac{|\det X|}{D_i(X)}\asymp|\det X| .
\end{align*}
All pairs of vertices are therefore at comparable distances,
\begin{align*}
 \norm{p_i-p_j}\asymp\delta,\qquad \delta\coloneqq|\det X| .
\end{align*}
We call this regime \emph{bounded shape}. The size $\delta$ can still
range over arbitrarily many scales as $X$ varies, so we cannot afford a
separate coordinate system for each scale.

\paragraph{Coordinates from an origin and a scale.}
A point $z\in\mathcal A$ and a number $a>0$ define a coordinate system
that works for $X$ whenever some vertex $p_j$ satisfies
\begin{align}\label{eq:ovcube}
 \norm{z-p_j}\lesssim a\lesssim\delta .
\end{align}
To see this, choose coordinates with $v=e_q$ and write $X_i=(u_i,h_i)$,
so that $p(X_i)=p\cdot u_i-h_i$. Apply to every label the linear map
\begin{align*}
 (u,h)\longmapsto\Big(u,\frac{z\cdot u-h}{a}\Big).
\end{align*}
The last coordinate of the $i$th column becomes $z(X_i)/a$. Since $p_j$
vanishes on every $X_i$ with $i\ne j$, and any other vertex vanishes on
$X_j$, \eqref{eq:ovcube} gives
\begin{align*}
 |z(X_i)|\lesssim\norm{z-p_j}\lesssim a\quad(i\ne j),\qquad
 |z(X_j)|\lesssim\delta .
\end{align*}
So all columns except possibly the $j$th are bounded. Dividing the
$j$th column by $\max\{1,|z(X_j)|/a\}$ makes it bounded too, and the
determinant keeps magnitude
\begin{align*}
 \frac{\delta/a}{\max\{1,|z(X_j)|/a\}}
 =\frac{\delta}{\max\{a,|z(X_j)|\}}\gtrsim1 .
\end{align*}
The scale $a$ may be much smaller than $\delta$. We only need a point
close to \emph{one} vertex, relative to a scale that is not too large.

\paragraph{Choosing the cubes.}
We take $z$ and $a$ to be the center and the diameter of a cube. Use nested
dyadic grids of cubes, and suppose for simplicity that the vertices
$p_1,\ldots,p_q$ of every tuple $X$ lie in one cube $T(X)$ of side
$\asymp\delta$. Then every cube inside $T(X)$ that contains a vertex
satisfies \eqref{eq:ovcube}, however small it is. We say that a chosen
cube of this kind \emph{serves} $X$.

Each vertex $p_j$ depends on $d$ labels only. Let $\nu_j$ be its law for
independent uniform labels. Visit the cubes from small to large. For a cube
$T$ let $R_T$ be what remains of it after removing the cubes chosen inside
$T$, and choose $T$ if
\begin{align*}
 g_T\coloneqq\sum_j\nu_j(R_T)\ge(c\rho)^d
\end{align*}
for a small constant $c$ depending on $q$. The sets $R_T$ of the chosen
cubes are disjoint, so we choose only $O(\rho^{-d})$ cubes.

\paragraph{Few tuples are missed.}
If no chosen cube serves $X$, then all $q$ vertices of $X$ lie in $R_T$ for
$T=T(X)$, and $T$ was not chosen. Each vertex alone does so with
probability at most $g_T<(c\rho)^d$. The $q$ events involve different
sets of $d$ labels, and the Loomis--Whitney inequality combines them into
\begin{align*}
 \Pr\{p_1,\ldots,p_q\in R_T\}
 \le\prod_{j=1}^q\nu_j(R_T)^{1/d}\le g_T^{1+1/d}\le c\rho g_T .
\end{align*}
The factor $c\rho$ is what we need, provided that the $g_T$ have a bounded
sum. The sets $R_T$ of nested cubes may overlap when none of the cubes
between them is chosen. In that case we replace $T(X)$ by the largest cube
that can be reached from it through cubes that are not chosen. All
vertices still lie in $R_T$ for the new cube $T$. The sets $R_T$ of these
largest cubes are disjoint, so $\sum_T g_T\le q$, and at most a fraction
$qc\rho$ of all tuples is missed (\cref{sec:stable}).

\subsection{Merging factors of projected volumes}\label{sec:ovmerge}

In general the volumes $D_s(X)$ cannot all be made comparable by
rescaling. We show that they factor into functions of single labels, and
that rescaling works once these functions agree. We then make them agree
by passing to smaller boxes, one pair of functions at a time. Assume
$q\ge3$ from now on.

\paragraph{Measuring progress.}
Let $M$ be the largest weight of a good box. The theorem says that
\begin{align*}
 L\coloneqq\frac{m}{M^{1/q}A^\tau},\qquad \tau\coloneqq\frac{q-1}{q}=\frac dq,
\end{align*}
is bounded in terms of $q$. Write $\mu$ for the law of independent
uniform labels and $\lambda(X)\coloneqq\wt(X)/m$ for the law of a random
target. If we restrict to a box $Q$ and keep $M$, the ratio becomes
\begin{align*}
 L_Q=L\frac{\lambda(Q)}{\mu(Q)^\tau} .
\end{align*}
Suppose boxes $Q$ cover an event of $\lambda$-probability $\gtrsim1$ and
$\sum_Q\mu(Q)^\tau\lesssim1$. Summing $\lambda(Q)$ shows that
$L_Q\gtrsim L$ for one of them. We may then continue inside this box,
since a bound on $L_Q$ gives one on $L$. We call $\mu(Q)^\sigma$ the
\emph{$\sigma$-cost} of $Q$, and we look for covers of bounded cost.

\paragraph{Sign covers on at most $d$ colors.}
Our first cover fixes the signs of determinants with at least one fixed
column. If $s\le d$ columns vary, taking the quotient by the others gives
an \emph{$s$-color determinant}, whose dual chart has dimension $s-1$.
Cut this chart into simplices, called \emph{cells}, each met by
hyperplanes of total mass at most $h$, where each label of a color with
$n_j$ labels has mass $1/n_j$. The first $s-1$ hyperplanes of a
tuple meet in a point of some cell. By induction on $s$ we may assume that
this cell is known, together with the sign of a remaining factor that
involves only the first $s-1$ colors.

If the last hyperplane misses the
cell, it has the whole cell on one side and the sign is decided. Otherwise
all $s$ labels belong to the lists of hyperplanes meeting the cell. We
recurse on the product of these lists, whose $s$ sides have mass at most
$h$. By random sampling, $O((h^{-1}\log(1/h))^{s-1})$ cells suffice
(\cref{lem:refine}). One round thus multiplies the $\sigma$-cost by
\begin{align*}
 \underbrace{O\big((h^{-1}\log(1/h))^{s-1}\big)}_{\text{cells}}\cdot
 \underbrace{h^{s\sigma}}_{\text{product of lists}} .
\end{align*}
For small $h$ this is below $1/2$ if $s\sigma>s-1$, and the total cost
is bounded (\cref{lem:signs}). We fix $\sigma$ with
\begin{align*}
 1-\frac1d<\sigma<\tau=1-\frac1q,
\end{align*}
which covers every $s\le d$. For $s=q$ we have $q\tau=q-1$, and nothing is
gained. This is why the sign of $\det X$ itself needs other arguments.

\paragraph{Factoring the projected volumes.}
Each $D_s(X)$ uses only $d$ colors, so we may pass to a box on which its
sign before taking absolute values is fixed. The labels of each color
can then be enclosed in a polytope with $O(1)$ vertices without losing
the sign (\cref{lem:enclose}). Write each label as a convex combination
of these vertices and expand. The result is a sum of \emph{vertex terms}
$T_a$, each a constant times one coefficient per color. No two have
opposite signs, so there is no cancellation and
\begin{align*}
 \max_a|T_a(X)|\le D_s(X)\lesssim\max_a|T_a(X)| .
\end{align*}
Each term is already a product of functions of single labels. Only the
index of the largest term depends on the whole tuple. After taking
logarithms, comparing two terms means testing
$\sum_j u_j(X_j)>b$ for some functions $u_j$ and a constant $b$. This is
again a $d$-color determinant test, since
\begin{align*}
 \det(e_1+w_1\ind,\ldots,e_d+w_d\ind)=1+\sum_j w_j
 =\sum_j u_j(X_j)-b,\qquad w_j\coloneqq u_j(X_j)-\frac{b+1}{d} .
\end{align*}
Another sign cover therefore fixes the largest term. On the resulting
box there are constants $c_s$ and positive functions $f_h^s$ with
(\cref{lem:factor})
\begin{align}\label{eq:ovunary}
 D_s(X)\asymp c_s\prod_{h\ne s} f_h^s(X_h)\qquad(s\in[q]).
\end{align}
If $f_h^s$ does not depend on $s$, we divide each label $X_h$ by its
value $f_h^s(X_h)$. Then $D_s\asymp c_s$, the constants are removed by
rescaling whole colors, and we are in the case of \cref{sec:ovstable}.

\paragraph{A single color to repair.}
Normalize the functions to equal one at a reference tuple, and let the
\emph{spread} of a function be its maximum divided by its minimum. If
$f_h^i/f_h^j$ has bounded spread, we may replace $f_h^i$ by $f_h^j$ at
the cost of a constant factor. This \emph{merge} leaves one function
fewer in color $h$, and at most $q(q-2)$ merges are possible.

Suppose no merge is available and some color still has two different
functions. Say that $h\notin\{i,j\}$ \emph{separates}
$i,j$ if $f_h^i\ne f_h^j$. Among three colors $h,i,j$, it is impossible
that $h$ separates $i,j$ and $i$ separates $h,j$. To see this, fix all
other labels and $X_j$. The projected columns of $X_h$ and $X_i$ then
have slopes $t_h,t_i$ in a plane, and \eqref{eq:ovunary} gives
\begin{align*}
 |t_h-t_i|\asymp a(X_h)b(X_i),\qquad
 a\coloneqq\frac{f_h^j}{f_h^i},\quad b\coloneqq\frac{f_i^j}{f_i^h},
\end{align*}
up to a factor independent of $X_h,X_i$. Both $a$ and $b$ have large
spread. Choose labels attaining their minima and maxima. The distance
between the two slopes at the maxima would exceed the sum of the other
three distances, against the triangle inequality. From this property it
follows that some pair $i,j$ is separated by exactly one color $k$
(\cref{lem:pair}). All other functions cancel in the quotient of
\eqref{eq:ovunary} for $s=j$ and $s=i$, leaving
\begin{align}\label{eq:ovtheta}
 \frac{D_j(X)}{D_i(X)}\asymp\theta(X_k)
 \frac{f_i^j(X_i)}{f_j^i(X_j)},\qquad
 \theta(X_k)\coloneqq\frac{c_j f_k^j(X_k)}{c_i f_k^i(X_k)} .
\end{align}
We can merge $f_k^i$ and $f_k^j$ on any box where $\theta$ has bounded
spread.

\paragraph{A box where $\theta$ hardly varies.}
Suppose we can compare $\theta(X_k)$, on an event of constant
$\lambda$-probability, with a ratio of two determinants that \emph{omit}
$X_k$. Each of them uses at most $d$ colors, so it factors as before.
On each box of a cover, the comparison becomes
\begin{align*}
 \prod_{h=1}^q u_h(X_h)\asymp1,\qquad u_k=\theta .
\end{align*}
Group the labels of color $h$ by the integer $t_h$ with
$2^{t_h}\le u_h<2^{t_h+1}$. Let $\nu_h(t_h)$ be the fraction of labels in
the group and $Q_t$ the product of the groups. Only $O(1)$ values $b$ of
$\sum_h t_h$ occur. For each of them the arithmetic--geometric mean
inequality gives
\begin{align*}
 \sum_{\sum_h t_h=b}\mu(Q_t)^{(q-1)/q}
 \le\frac1q\sum_{\ell=1}^q\sum_{\sum_h t_h=b}\prod_{h\ne\ell}\nu_h(t_h)
 =1 ,
\end{align*}
since any $q-1$ of the indices determine the last one. Here $\mu$
and $\nu_h$ are taken within one box of the cover, and the exponent is
exactly $\tau$. Summing over the cover, the boxes $Q_t$ have bounded
$\tau$-cost, one of them keeps
$\gtrsim L$, and $\theta$ varies by at most a factor two on it
(see \eqref{eq:holder} in \cref{lem:freeze}). Everything now rests on the comparison.

\subsection{Why two fixed labels suffice}\label{sec:ovline}

For a fixed vector $U$, Cramer's rule expresses $p_k(U)$ as a quotient of
two determinants omitting $X_k$, and the denominator does not depend on
$U$. For fixed $U,V$ the ratio $|p_k(U)|/|p_k(V)|$ is therefore a ratio of
two determinants of the desired kind. We will show that if $L$ is large,
some fixed $U,V$ satisfy
\begin{align}\label{eq:ovgoal}
 |p_k(U)|\asymp\theta(X_k)|p_k(V)|\qquad
 \text{with $\lambda$-probability}\gtrsim1 .
\end{align}
If $L$ is not large, there is nothing to prove. The vectors $U,V$ will be
rescaled labels of colors $i$ and $j$. We first compare their values at
$p_i$ and $p_j$ for independent labels, and then move to $p_k$ and to
random targets.

\paragraph{Distances on a line.}
Take labels $X'_i,X'_j$ and rescale them to the \emph{anchors}
\begin{align*}
 U\coloneqq\frac{X'_i}{f_i^j(X'_i)},\qquad
 V\coloneqq\frac{X'_j}{f_j^i(X'_j)} .
\end{align*}
Fix the labels of $X$ outside colors $i,j$. Their hyperplanes meet in a
line $\ell$ through $p_i$ and $p_j$. The functions $p\mapsto p(U)$ and
$p\mapsto p(V)$ are affine on $\ell$, with zeros $t_U$ and $t_V$. Their
slopes are proportional to projected volumes, so
\eqref{eq:ovtheta} shows that the ratio of the slopes is
$\asymp\theta(X_k)$. The rescaling in $U,V$ cancels the remaining
factors. Hence
\begin{align}\label{eq:ovslopes}
 \frac{|p(U)|}{\theta(X_k)|p(V)|}\asymp
 \frac{|p-t_U|}{|p-t_V|}\qquad(p\in\ell,\ p\ne t_V).
\end{align}
The comparison in \eqref{eq:ovgoal} has become one of distances, although
at points of $\ell$ and not yet at $p_k$.

\paragraph{Marking points.}
Sample $J$ anchors $U$ and $J$ anchors $V$ from uniform labels. At a
point $p\in H_k$ give them the scores $|p(U)|$ and $\theta(X_k)|p(V)|$.
Let $C$ be a large constant. If some score vanishes or some ratio
\begin{align*}
 \frac{|p(U)|}{\theta(X_k)|p(V)|}
\end{align*}
lies in $[1/C,C]$, leave $p$ unmarked. Otherwise mark $p$ with the color,
$i$ or $j$, of the smallest score. For uniform independent labels,
\begin{align}\label{eq:ovmarks}
 \Pr\{p_i\text{ gets mark }i\}\le\frac1{J+1},\qquad
 \Pr\{p_j\text{ gets mark }j\}\le\frac1{J+1},
\end{align}
averaged over the anchors. For the first bound, recall that $p_i$ is the
point where $H_j$ cuts $\ell$. So $p_i$ and the $J$ zeros $t_V$ come from
$J+1$ independent labels of color $j$, and each is equally likely to
play the role of $p_i$. We claim that at most one of these points can
receive mark $i$ in that role.

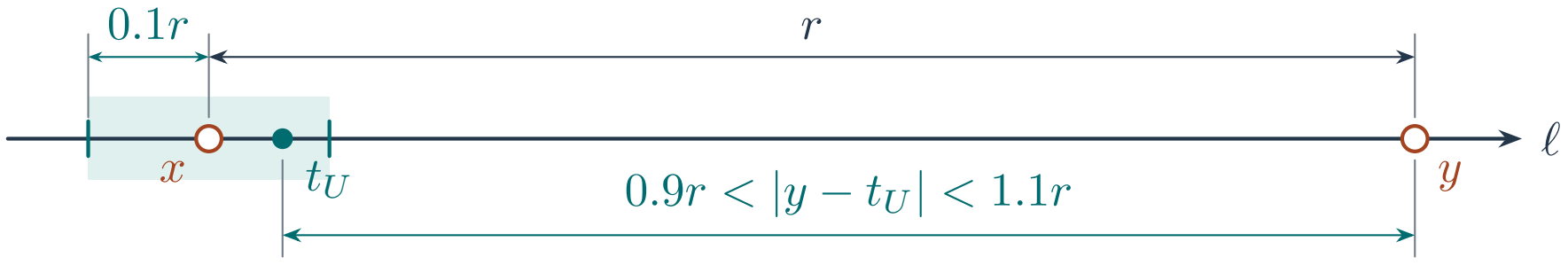
\begin{figure}[ht]
 \centering
 \begin{tikzpicture}[font=\small,ink,line join=round,line cap=round]
 \fill[mist] (.6,-.31) rectangle (2.4,.31);
 \draw[ink,thick,-{Stealth[length=5pt]}] (0,0)--(11.3,0) node[right] {$\ell$};
 \draw[sea,thick] (.6,-.13)--(.6,.13) (2.4,-.13)--(2.4,.13);
 \foreach \x in {1.5,10.5}{\draw[rust,thick,fill=white] (\x,0) circle (2.7pt);}
 \fill[sea] (2.05,0) circle (2.2pt);
 \node[below left=1pt,rust] at (1.5,0) {$x$};
 \node[below right=1pt,rust] at (10.5,0) {$y$};
 \node[below right=1pt,sea] at (2.05,0) {$t_U$};
 \foreach \x in {.6,1.5,10.5}{\draw[ink!65,thin] (\x,.16)--(\x,.78);}
 \draw[sea,{Stealth[length=3pt]}-{Stealth[length=3pt]}] (.6,.61)--(1.5,.61)
   node[midway,above] {$0.1r$};
 \draw[{Stealth[length=4pt]}-{Stealth[length=4pt]}] (1.5,.61)--(10.5,.61)
   node[midway,above] {$r$};
 \foreach \x in {2.05,10.5}{\draw[ink!65,thin] (\x,-.16)--(\x,-.88);}
 \draw[sea,{Stealth[length=4pt]}-{Stealth[length=4pt]}] (2.05,-.72)--(10.5,-.72)
   node[midway,above] {$0.9r<|y-t_U|<1.1r$};
\end{tikzpicture}
 \caption{Two candidate color-$j$ cuts $x,y$ at distance $r$. If $x$
 gets mark $i$ when $y$ is an anchor zero, the zero $t_U$ of the smallest
 score lies in the shaded interval. Seen from $y$, the distances to $x$
 and $t_U$ differ by less than $r/10$, so $y$ stays unmarked when $x$ is
 an anchor zero.}
 \label{fig:gap}
\end{figure}

Suppose $x$ receives mark $i$, with smallest score at $U$, and let $y$ be
any other of the points. Then $y$ was an anchor zero, and
\eqref{eq:ovslopes} gives, for $C$ large,
\begin{align*}
 |x-t_U|\le\tfrac1{10}|x-y| .
\end{align*}
Seen from $y$, the points $x$ and $t_U$ are thus almost equally far away,
\begin{align*}
 0.9\le\frac{|y-t_U|}{|y-x|}\le1.1 .
\end{align*}
When $y$ plays the role of $p_i$, the point $x$ is an anchor zero. By
\eqref{eq:ovslopes} the corresponding ratio at $y$ lies in $[1/C,C]$, so
$y$ stays unmarked (\cref{fig:gap}). This proves the claim. We fix
anchors for which the two probabilities in \eqref{eq:ovmarks} have sum
at most $2/(J+1)$.

\paragraph{Two estimates for random targets.}
We need to move from $p_i,p_j$ to $p_k$, and from $\mu$ to $\lambda$. For
the first step, \emph{agreement} says that for a fixed vector $W$ and any
two colors $a,b$,
\begin{align}\label{eq:ovagree}
 \tfrac12|p_b(W)|\le|p_a(W)|\le2|p_b(W)|\qquad
 \text{outside $\lambda$-probability }O(1/L) .
\end{align}
For the second, \emph{transfer} says that for $L\ge J^{3d+1}$ and some
$\alpha>0$ depending only on $q$,
\begin{align}\label{eq:ovtransfer}
 \lambda\{p_i\text{ gets mark }i\}+\lambda\{p_j\text{ gets mark }j\}
 \lesssim(\log J)^d(J^{-\alpha}+J^{-1}) .
\end{align}
Before explaining them, we derive \eqref{eq:ovgoal}.

First choose $J$, depending only on $q$, so that the right side of
\eqref{eq:ovtransfer} contributes at most $1/4$. Then take $L$ so large
that \eqref{eq:ovagree} holds for all $2J$ anchors and the colors $i,j,k$
outside probability $1/4$. Consider one of the remaining targets, and
suppose that at $p_k$ every ratio of an $i$-score to a $j$-score lies
outside $[1/(4C),4C]$. By \eqref{eq:ovagree} each ratio changes by at most
a factor four on passing to $p_i$ or $p_j$. At both points it is thus
outside $[1/C,C]$, and on the same side. All scores are nonzero there by
general position. So $p_i$ and $p_j$ receive the
\emph{same} mark. If it is $i$, then $p_i$ gets mark $i$. If it is $j$,
then $p_j$ gets mark $j$. Both were excluded. Hence on
$\lambda$-probability at least $1/2$ some pair $U,V$ has ratio in
$[1/(4C),4C]$ at $p_k$. One of the $J^2$ pairs does so with probability
at least $1/(2J^2)\gtrsim1$, which is \eqref{eq:ovgoal}.

\paragraph{Agreement.}
Write $X[a\leftarrow W]$ for $X$ with its column $a$ replaced by $W$, and
put
\begin{align*}
 F\coloneqq\det X,\quad
 \phi_a\coloneqq\det X[a\leftarrow W],\quad
 g_a\coloneqq\det X[a\leftarrow v],\quad
 G\coloneqq\det X[a\leftarrow W,b\leftarrow v] .
\end{align*}
Cramer's rule gives $p_a(W)=-\phi_a/g_a$, and a $2\times2$ cofactor
identity gives
\begin{align}\label{eq:ovcofactor}
 FG=\phi_a g_b-\phi_b g_a .
\end{align}
If \eqref{eq:ovagree} fails, the two terms on the right are not close to
each other, so they cannot nearly cancel,
\begin{align*}
 |\phi_a g_b|+|\phi_b g_a|\lesssim|FG| .
\end{align*}
The five determinants $\phi_a,\phi_b,g_a,g_b,G$ omit a column of $X$. By a
sign cover we may expand each of them into vertex terms without
cancellation. The same enclosures expand $F$, but there the terms may have
different signs. We claim that on the event of disagreement they still
cancel very little.

Fix a vertex term $T$ of $F$. For $S\subseteq[q]$ let $X^S$ arise from $X$
by doubling the coefficient that $T$ uses in each column of $S$. In the
five determinants all terms have one sign, so their magnitudes grow by a
factor between $1$ and $2^q$. In particular $|G|$ does not decrease, and
\eqref{eq:ovcofactor} yields
\begin{align*}
 |F(X^S)|\le\frac{4^q\big(|\phi_a g_b|+|\phi_b g_a|\big)}{|G|}
 \lesssim|F(X)| ,
\end{align*}
where the middle expression is taken at $X$. The alternating sum of
$F(X^S)$ over $S$ leaves only the term $T$, so
\begin{align*}
 |T|=\Big|\sum_{S\subseteq[q]}(-1)^{q-|S|}F(X^S)\Big|\lesssim|F(X)| .
\end{align*}
Thus every vertex term of $F$ is at most a constant times $|F(X)|$. This
is what we need to find good boxes directly. Suppose tuples with this
property have density $\rho_0$ in a box of $A_0$ tuples. In the basis of
the largest vertex term their matrices have bounded principal minors and
determinant bounded away from zero. A diagonal similarity then bounds
all entries. By rounding with $O(1/\rho_0)$ samples per entry, we need
only $O(\rho_0^{-(q-1)})$ similarities for a constant fraction of these tuples, because each is
determined by at most $q-1$ entries (\cref{lem:scaling}). Hence
\begin{align*}
 M\gtrsim\frac{A_0\rho_0}{\rho_0^{-(q-1)}}=A_0\rho_0^q .
\end{align*}
Rewritten in terms of $L$, this bounds the $\lambda$-probability of
disagreement in a box $Q$ by $O(\mu(Q)^\tau/L)$. Summing over the
sign cover gives \eqref{eq:ovagree} (\cref{lem:agree}).

\paragraph{Transfer.}
We first pass to a box maximizing $L_Q$. Afterwards
$\lambda(Q)\le\mu(Q)^\tau$ for every box $Q$, so to bound a
$\lambda$-probability it suffices to cover the event by boxes of small
total $\tau$-cost. Consider the event that $p_i$ gets mark $i$. For a
fixed label $X_k$ it is described by $O(J^2)$ affine tests on $p_i\in H_k$.

Cut $\mathcal A$ into a family $\mathcal C$ of
$O((h^{-1}\log(1/h))^d)$ cells, each met by hyperplanes of total mass at
most $h\coloneqq J^{-3}$. This needs every single label to have mass at most
$h^2$, which holds when $L$ is large (\cref{lem:mass}). In a cell $\Delta$, list the labels $X_k$ for
which at least one point of $\Delta\cap H_k$ gets mark $i$. We replace the
event by the larger one that $X_k$ is listed in the cell of $p_i$. Let
$u_\Delta$ be the $\mu$-probability that this happens in the cell $\Delta$.
Then
\begin{align}\label{eq:ovlisted}
 \sum_{\Delta\in\mathcal C}u_\Delta\lesssim\frac1J+J^2h\lesssim\frac1J .
\end{align}
The first term is \eqref{eq:ovmarks}. The second bounds the cases in which
the cell of $p_i$ meets the boundary of one of the tests, which has
$\mu$-probability $O(h)$ for each test. To see this, fix $X_k$ and extend
each of the other $d-1$ labels defining $p_i$ to a random set of
$r\asymp1/h$ labels. For every color count the labels $Z$ of its set with
$p_i(Z)<0$. The vector of these \emph{ranks} is uniform on
$\{0,\ldots,r-1\}^{d-1}$, because $\det X[i\leftarrow v]$ has a fixed sign on
our box. The boundary of a test is a hyperplane in $H_k$
and meets only $O(r^{d-2})$ rank vectors, a fraction $O(1/r)=O(h)$ of all.
With constant probability the added hyperplanes miss the cell of $p_i$, and
then a boundary meeting this cell has nearly the same ranks as $p_i$
(\cref{lem:transfer}).

It remains to cover the listed tuples in a cell $\Delta$. The $d$
hyperplanes through $p_i$ meet $\Delta$. A sign cover on their lists, each
of mass at most $h$, gives boxes $Q$ in $d$ colors with $\mu$-probabilities
\begin{align*}
 v_Q\le u_\Delta,\qquad \sum_Q v_Q^\sigma\lesssim h^{d\sigma} .
\end{align*}
The omitted label $X_i$ is not restricted yet. Here we use agreement
once more. Applied to the facets of the cells, it puts all of
$p_1,\ldots,p_q$ in the same cell, outside $\lambda$-probability
$O(|\mathcal C|/L)$. Then $H_i$, which contains $p_j$, also meets $\Delta$
and belongs to a list of mass at most $h$. With
$\alpha\coloneqq\tau-\sigma>0$, the cost in one cell is
\begin{align*}
 \sum_Q(hv_Q)^\tau\le h^\tau u_\Delta^\alpha\sum_Q v_Q^\sigma
 \lesssim h^{\tau+d\sigma}u_\Delta^\alpha .
\end{align*}
Since $\tau+d\sigma=d(1-\alpha)$, summing over the cells with H\"older's
inequality and \eqref{eq:ovlisted} gives
\begin{align*}
 h^{d(1-\alpha)}\sum_{\Delta\in\mathcal C}u_\Delta^\alpha
 \le\big(h^d|\mathcal C|\big)^{1-\alpha}
    \Big(\sum_{\Delta\in\mathcal C}u_\Delta\Big)^\alpha
 \lesssim(\log J)^dJ^{-\alpha} .
\end{align*}
The powers of $h$ cancel exactly, and only a logarithm remains. The
exceptional probability $O(|\mathcal C|/L)$ is at most a constant times
$(\log J)^dJ^{-1}$ for $L\ge J^{3d+1}$. This proves
\eqref{eq:ovtransfer}.

\subsection{Why the exponent is sharp}\label{sec:ovsharp}

For the upper bound we need a family of density $\eps$ in which every
point lies in at most an $O(\eps^q)$ fraction of all $n^q$ tuples, apart
from the unavoidable vertex incidences. We put the points on a cycle of
$q$ edges of a simplex. In the hyperplane $\sum_i z_i=1$ of $\R^q$, with
indices modulo $q$, let
\begin{align*}
 X_i=\frac{e_i+e^{x_i}e_{i+1}}{1+e^{x_i}},\qquad x_i\in[-T,T],
\end{align*}
and choose the simplices whose parameters satisfy $1\le s\le2$ for
$s\coloneqq\sum_i x_i$. They form a fraction $\eps\asymp1/T$ of all
tuples. It suffices to show that for every $z$ the set of
$x$ in this slab whose simplex contains $z$ has volume $O(1)$, since then
its fraction is
\begin{align*}
 \frac{O(1)}{(2T)^q}\lesssim\eps^q .
\end{align*}

If $z$ is covered, then $z=\sum_i c_i(e_i+e^{x_i}e_{i+1})$ with $c_i\ge0$.
Put $w_i\coloneqq\exp(\sum_{h<i}x_h)$, $y_i\coloneqq z_i/w_i$ and
$b_i\coloneqq c_i/w_i$. The equations become
\begin{align*}
 y_1=b_1+e^s b_q,\qquad y_i=b_i+b_{i-1}\quad(2\le i\le q).
\end{align*}
Rotate the cycle so that $y_1$ is smallest up to a factor $e^2$. In the alternating sum of the
other equations all internal $b_i$ cancel, and
\begin{align}\label{eq:ovpath}
 \Big|\sum_{i=2}^q(-1)^iy_i\Big|=|b_1+(-1)^qb_q|\le y_1 .
\end{align}
This is a strong restriction when some $y_i$ is much larger than $y_1$.
Let $R$ measure how far the parameters $x_i$ are from $\log(z_{i+1}/z_i)$,
leaving out $x_q$ and the one parameter chosen next. If $R$ is large,
for $z$ with positive coordinates, some suffix $\sum_{i\ge j}(-1)^iy_i$ has magnitude $\gtrsim e^Ry_1$. With the
other parameters fixed, this suffix is a constant times $e^{-x_{j-1}}$,
while \eqref{eq:ovpath} confines it to an interval of length $2y_1$. So
$x_{j-1}$ lies in an interval of length $O(e^{-R})$. The slab leaves
length one for $x_q$, and the other $q-2$ parameters have $O((r+1)^{q-2})$
volume for $r\le R<r+1$. Altogether the volume is at most a constant times
\begin{align*}
 \sum_{r\ge0}(r+1)^{q-2}e^{-r}=O(1)
\end{align*}
(\cref{lem:volume}). Replacing the intervals by grids of points, and
moving the points slightly into convex position, adds only the terms
$1+m/n$. Very sparse families need a separate choice of tuples
(\cref{sec:construction}).

\section{A cyclic family of simplices}\label{sec:construction}

We construct the examples for \cref{thm:closed} first on the edges of a
simplex. We will perturb the points only after bounding closed depth.

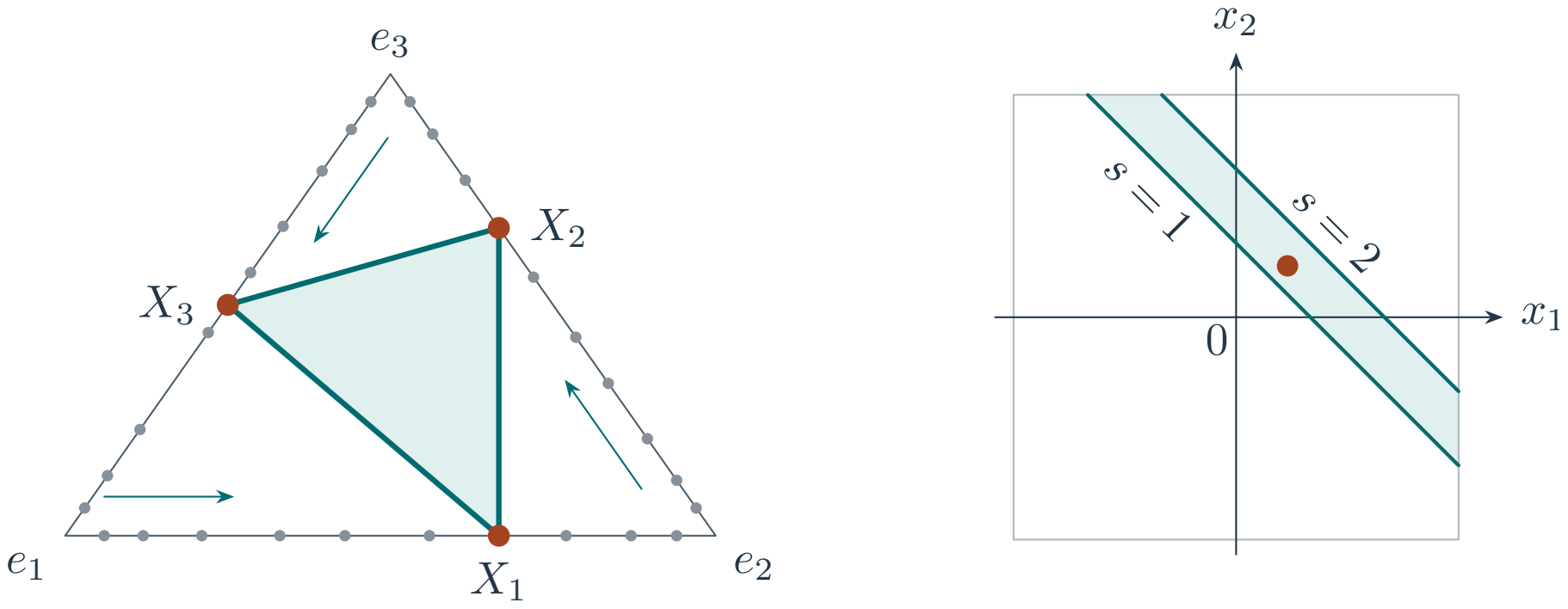
\begin{figure}[ht]
 \centering
 \begin{tikzpicture}[font=\small,ink,line join=round,line cap=round]
  \begin{scope}
    \coordinate (a) at (0,0);
    \coordinate (b) at (5,0);
    \coordinate (c) at (2.5,3.55);
    \coordinate (u) at ($(a)!0.666667!(b)$);
    \coordinate (v) at ($(b)!0.666667!(c)$);
    \coordinate (w) at ($(c)!0.5!(a)$);
    \draw[ink!80] (a)--(b)--(c)--cycle;
    \foreach \x/\y in {a/b,b/c,c/a}{
      \foreach \r in {.06,.12,.21,.33,.43,.56,.77,.87,.94}{
         \fill[ink!55] ($(\x)!\r!(\y)$) circle (1.25pt);
      }
    }
    \filldraw[fill=mist,draw=sea,very thick] (u)--(v)--(w)--cycle;
    \foreach \x in {u,v,w}{\fill[rust] (\x) circle (2.4pt);}
    \node[below left] at (a) {$e_1$};
    \node[below right] at (b) {$e_2$};
    \node[above] at (c) {$e_3$};
    \node[below=2pt] at (u) {$X_1$};
    \node[right=3pt] at (v) {$X_2$};
    \node[left=3pt] at (w) {$X_3$};
    \draw[sea,-{Stealth[length=4pt]}] (.30,.30)--(1.3,.30);
    \draw[sea,-{Stealth[length=4pt]}] (4.43,.36)--(3.84,1.20);
    \draw[sea,-{Stealth[length=4pt]}] (2.48,3.06)--(1.91,2.25);
  \end{scope}
  \begin{scope}[shift={(9,1.68)},scale=.57]
    \clip (-4.1,-3.5) rectangle (4.35,4.25);
    \fill[mist] (-2,3)--(-1,3)--(3,-1)--(3,-2)--cycle;
    \draw[thin,ink!35] (-3,-3) rectangle (3,3);
    \draw[-{Stealth[length=4pt]}] (-3.25,0)--(3.6,0) node[right] {$x_1$};
    \draw[-{Stealth[length=4pt]}] (0,-3.2)--(0,3.57) node[above] {$x_2$};
    \draw[thick,sea] (-2,3)--(3,-2);
    \draw[thick,sea] (-1,3)--(3,-1);
    \node[rotate=-45,anchor=south,inner sep=3pt] at (1.08,.92) {$s=2$};
    \node[rotate=-45,anchor=north,inner sep=3pt] at (-.9,1.9) {$s=1$};
    \fill[rust] (.693147,.693147) circle (4.1pt);
    \node[below left,inner sep=1.5pt] at (0,0) {$0$};
  \end{scope}
\end{tikzpicture}
 \caption{The planar construction before perturbation. The arrows indicate
 increasing parameters. The highlighted triangle has
 $(x_1,x_2,x_3)=(\log 2,\log 2,0)$. At right, the slice $x_3=0$ of the
 slab $1\le s\le2$ contains the marked parameter pair.}
 \label{fig:cycle}
\end{figure}

Work in the affine hyperplane $\sum_{i=1}^q z_i=1$ in $\R^q$, with indices
read cyclically, so $e_{q+1}=e_1$. For $x=(x_1,\ldots,x_q)$ let
\begin{align}\label{eq:cyclic}
 X_i\coloneqq\frac{e_i+e^{x_i}e_{i+1}}{1+e^{x_i}},\qquad
 S(x)\coloneqq\conv\{X_1,\ldots,X_q\},\qquad s\coloneqq\sum_i x_i.
\end{align}
The retention rule is $1\le s\le 2$ (see \cref{fig:cycle}). Write $A(x)$ for the matrix of
unnormalized columns $e_i+e^{x_i}e_{i+1}$.
Its only nonzero determinant terms are the identity and the full cycle.
Hence $\det A(x)=1+(-1)^{q-1}e^s$ has a fixed nonzero sign on this slab.
There, $z\in S(x)$ is equivalent to $A(x)^{-1}z\ge0$ coordinatewise.
Indeed, multiplying the coefficients by the column sums gives barycentric
coordinates.

\subsection{Counting on the cycle}

Put $N\coloneqq\lfloor n/q\rfloor$. For $4\le T\le N/8$ take as the possible values
of each $x_i$ the $N$ midpoints of equal subintervals of $[-T,T]$.
The $q$ open edges in \eqref{eq:cyclic} are distinct since $q\ge3$. Each grid tuple thus represents
a distinct unordered set of $q$ labels. Denote the number of retained tuples
by $m_0$. For $N$ sufficiently large in terms of $q$,
\begin{align}\label{eq:gridcount}
 c_0 N^q/T\le m_0\lesssim_q N^q/T,\qquad
 c_0=\tfrac14(4q)^{1-q}.
\end{align}
Indeed, the last variable is restricted to an interval of length one.
If the first $q-1$ variables belong to $[-T/(2q),T/(2q)]$, the entire
interval is available. There are at least $N/(4q)$ choices for each of
these first variables and at least $N/(4T)$ choices in the last interval.

We count on the grid and in continuous space at once. The same
cancellation that confines one coordinate to a short interval will
pay for the other $q-2$ free coordinates.

\begin{lemma}\label{lem:volume}
For every $z$ with $\sum_i z_i=1$, the set
$\{x\in\R^q:1\le s\le2,\ z\in S(x)\}$ has $q$-dimensional volume $O_q(1)$.
On the grid above its cardinality is
\begin{align}\label{eq:griddepth}
 O_q\left(N^q/T^q+N^{q-1}/T\right).
\end{align}
\end{lemma}

\begin{proof}
For a covered point $z$ we have $z=A(x)c$ with $c\ge0$. Put
\begin{align*}
 w_i\coloneqq\exp\Big(\sum_{h<i}x_h\Big),\qquad
 y_i\coloneqq\frac{z_i}{w_i},\qquad b_i\coloneqq\frac{c_i}{w_i}\ge0 .
\end{align*}
The equations $z=A(x)c$ become
\begin{align}\label{eq:path}
 y_1=b_1+e^s b_q,\qquad y_i=b_i+b_{i-1}\quad(2\le i\le q).
\end{align}
We may start the cycle at any index $l$ and recompute these quantities.
This multiplies the old $y_i$ by $w_l$ for $i\ge l$ and by $w_l e^{-s}$ for
$i<l$. We start at a minimum of $y$. Since $s\le2$, the new order satisfies
\begin{align}\label{eq:minfirst}
 y_i\ge e^{-2}y_1\qquad(i\in[q]).
\end{align}
We bound the volume for one choice of $l$ and sum over the $q$ choices.

\emph{One short interval.}
Put $S_j\coloneqq\sum_{i=j}^q(-1)^i y_i$ for $2\le j\le q$ and
$S_{q+1}\coloneqq0$. All internal terms of \eqref{eq:path} cancel in $S_2$, so
\begin{align*}
 |S_2|=|b_1+(-1)^q b_q|\le b_1+e^sb_q=y_1 .
\end{align*}
Let $M_*\coloneqq\max_{2\le i\le q}y_i$. It is positive, since otherwise all
$b_i$ vanish. As $y_i=|S_i-S_{i+1}|$, some $j\ge2$ satisfies
$|S_j|\ge M_*/2$.

Fix $j$ and all variables except $x_{j-1}$ and $x_q$. In the rotated order
$w_1=1$, so $y_1=z_1$ is fixed. The variable $x_{j-1}$ enters $y_i$ only for
$i\ge j$, through a common factor. Hence
\begin{align*}
 S_2=P+S_j,\qquad S_j=Qe^{-x_{j-1}},
\end{align*}
where $P$ and $Q\ne0$ are fixed. By the bound on $S_2$, the value $S_j$ lies
in the interval of length $2y_1$ centered at $-P$.

If $y_1=0$, this determines $x_{j-1}$. Suppose that $y_1>0$. Then every $z_i$
is positive. Measure the remaining fixed variables by
\begin{align*}
 R\coloneqq\max_{i<q,\ i\ne j-1}
   \Big|x_i-\log\frac{z_{i+1}}{z_i}\Big|
 =\max_{i<q,\ i\ne j-1}\Big|\log\frac{y_i}{y_{i+1}}\Big|.
\end{align*}
By \eqref{eq:minfirst} all $y_i$ lie
between $e^{-2}y_1$ and $e^2M_*$. Therefore $e^R\le e^4M_*/y_1$, and
\begin{align*}
 |S_j|\ge\frac{M_*}2\ge\frac{e^{R-4}y_1}2 .
\end{align*}
The sign of $S_j$ is that of $Q$. On an interval of length $2y_1$ on which
$|S_j|$ has this lower bound, $\log|S_j|=\log|Q|-x_{j-1}$ varies by at most
\begin{align*}
 \frac{2y_1}{e^{R-4}y_1/2}=4e^{4-R}.
\end{align*}
Thus $x_{j-1}$ is confined to an interval of length $4e^{4-R}$.

\emph{Summing the lengths.}
Once the other variables are fixed, the slab confines $x_q$ to an interval of
length one. If $r\le R<r+1$ for an integer $r\ge0$, each of the $q-2$
variables in the definition of $R$ lies in an interval of length $2(r+1)$.
The volume with $y_1>0$ is therefore at most
\begin{align*}
 \sum_{r\ge0}\big(2(r+1)\big)^{q-2}\cdot4e^{4-r}=O_q(1),
\end{align*}
and the part with $y_1=0$ has volume zero.

\emph{Counting on the grid.}
The mesh is $\Delta\coloneqq2T/N\le1/4$, and an interval of length $\lambda$
contains at most $\lambda/\Delta+1$ grid values. For fixed values of the
other variables there are at most
\begin{align*}
 \frac{4e^{4-R}}\Delta+1
\end{align*}
choices of $x_{j-1}$, and at most one if $y_1=0$. In both cases there are then $O(1/\Delta)$ choices of
$x_q$. The first term sums over the fixed variables as above, giving
$O_q(\Delta^{-q})=O_q(N^q/T^q)$. The second term contributes at most
$N^{q-2}\cdot O(1/\Delta)=O(N^{q-1}/T)$. This proves \eqref{eq:griddepth}.
\end{proof}

For very sparse families we will use just one edge of the cycle.

\begin{lemma}\label{lem:pin}
If $1\le s\le2$ and $z\in S(x)$, there is an $i$ with $z_i z_{i+1}>0$ and
\begin{align}\label{eq:pin}
 \left|x_i-\log(z_{i+1}/z_i)\right|\le5.
\end{align}
\end{lemma}

\begin{proof}
In \eqref{eq:path} take $b_i$ largest. Both $y_i$ and $y_{i+1}$ are
between $b_i>0$ and $(1+e^2)b_i$. The ratio $w_{i+1}/w_i$ is $e^{x_i}$
except at $i=q$, where it is $e^{x_q-s}$. Now $\log(1+e^2)+2<5$.
\end{proof}

\subsection{Prescribing the family size and perturbing the points}

We now choose $T$ according to $m$, select $m$ of the retained tuples, and
move the points into convex position. This proves the upper bound in
\cref{thm:closed}.

\begin{proposition}\label{prop:example}
For every $n\ge q$ and $1\le m\le\binom nq$, some $n$ points in general
and convex position span a family of $m$ simplices with maximum closed
depth $O_d(1+m/n+m^q/n^{q(q-1)})$.
\end{proposition}

\begin{proof}
\emph{Large families.}
If $N$ is bounded in terms of $q$, or if $m\ge c_0N^q/4$, take any $m$
simplices on $n$ distinct points of the moment curve
$t\mapsto(t,t^2,\ldots,t^d)$. These points are in general position by the
Vandermonde determinant. They are in convex position, since $2t x_1-x_2$ is
maximal on the curve exactly at the point with parameter $t$. The depth is
at most $m$. In the second case this suffices because $m\gtrsim_q n^q$.

\emph{Intermediate families.}
Otherwise put $T\coloneqq c_0N^q/m>4$ and suppose that $T\le N/8$. By
\eqref{eq:gridcount} at least $c_0N^q/T=m$ tuples are retained. We keep any
$m$ of them. The two terms of \eqref{eq:griddepth} have the desired orders,
since $N\asymp_q n$ and
\begin{align*}
 \frac{N^q}{T^q}=\frac{m^q}{c_0^q N^{q(q-1)}},\qquad
 \frac{N^{q-1}}T=\frac{m}{c_0 N}.
\end{align*}

\emph{Sparse families.}
It remains to deal with $m<8c_0N^{q-1}$. Take $T=N/8$. The mesh is $1/4$, and
\eqref{eq:gridcount} gives $m_0\ge8c_0N^{q-1}>m$. Let the \emph{degree} of a
label be the number of chosen tuples containing it. By \cref{lem:pin}, every
retained tuple whose simplex contains $z$ has a parameter $x_i$ within $5$ of
$\log(z_{i+1}/z_i)$, as in \eqref{eq:pin}. For each $i$ there are at most $41$
such grid values.
Hence
\begin{align*}
 \text{closed depth at }z\le41q\cdot\max(\text{degree of a label}),
\end{align*}
and it suffices to choose $m$ retained tuples in which every label has degree
$O_q(1+m/N)$.

A label lies in at most $5N^{q-2}$ retained tuples. Indeed, $q-2$ of the
other coordinates are arbitrary, and the slab leaves at most five values
for the last one. For $m\ge m_0/2$ we have $5N^{q-2}\lesssim_q m/N$, and any
$m$ retained tuples will do.

For $m<m_0/2$ put $B\coloneqq\lceil C(1+m/N)\rceil$ with $C=C(q)$ large. Add
retained tuples one at a time, avoiding labels that already have degree $B$.
At each step at most $qm/B\le qN/C$ labels are avoided. They exclude at most
\begin{align*}
 \frac{qN}C\cdot5N^{q-2}=\frac{5q}C N^{q-1}<\frac{m_0}4
\end{align*}
tuples. Fewer than $m_0/2$ tuples have been taken, so another one is
available. After $m$ steps every label has degree at most $B$.

\emph{Keeping the depth under perturbation.}
In the two grid cases put the fewer than $q$ unused points at distinct new
positions on the open edges, and keep the chosen label sets fixed from now
on. We claim that sufficiently small perturbations of the points do not
increase the maximum closed depth. Otherwise there are perturbations tending
to zero for which one fixed larger subfamily has a common point. Pass to a
subsequence along which these points and their barycentric coefficients
converge. The limit lies in all simplices of the subfamily before
perturbation, a contradiction.

\emph{Convex position.}
Move the point with parameter $t$ on the edge from $e_i$ to $e_{i+1}$ to
\begin{align*}
 P_i(t)\coloneqq(1-t)e_i+t e_{i+1}+\eta t(1-t)u,\qquad
 u\coloneqq e_i+e_{i+1}-(2/q)\ind .
\end{align*}
Let $f(z)=z_i+z_{i+1}$ and $g(z)=(z_{i+1}-z_i)/2$. Then $f(u)>0$ and
$g(u)=0$, so
\begin{align*}
 f(P_i(t))=1+\eta f(u)t(1-t),\qquad g(P_i(t))=t-\tfrac12 .
\end{align*}
For a point with parameter $t_0$ consider the linear functional
$f_0\coloneqq f-\eta f(u)(1-2t_0)g$. Completing the square gives
\begin{align*}
 f_0(P_i(t_0))-f_0(P_i(t))=\eta f(u)(t-t_0)^2,
\end{align*}
so $f_0$ is larger at $P_i(t_0)$ than at any other point of this edge. At the
points of the other open edges $f<1$ for $\eta=0$, and hence
$f_0<f_0(P_i(t_0))$ for small $\eta$. By finiteness one small $\eta>0$ works for
all points.

A further generic perturbation in the unit-sum hyperplane avoids all affine
dependencies of $q$ labels. If it is small enough, it preserves the strict
maxima and the bound on the closed depth.
\end{proof}

\subsection{Counting interiors only}\label{sec:boundary}

The term $m/n$ in \eqref{eq:closed} counts hits at vertices. When only
interiors count, it remains in the plane but can fail for $d\ge3$.

\begin{proposition}\label{prop:interiors}
In the plane, \eqref{eq:closed} also holds for the minimum maximum open
depth. In each fixed dimension $d\ge3$ there are examples in general and
convex position with $m/n\to\infty$ and maximum open depth one.
\end{proposition}

\begin{proof}
For the planar lower bound we recall Eppstein's angle
argument~\cite[Theorem~1]{Epp93}.
The sum of the angles of the $m$ triangles is $\pi m$. At some vertex
the incident angles sum to at least $\pi m/n$. Take a sufficiently small
circle about that vertex. A uniform point on the circle is interior to
at least $m/(2n)$ of the triangles in expectation. This supplies the
middle term, and \cref{thm:main,prop:example} give the remaining bounds.

For $d\ge3$ we use the lower faces of the moment curve lifted by one
coordinate. We include the polynomial argument behind Gale's evenness
criterion for cyclic polytopes (see Gale~\cite[Theorem~3]{Gale63} for
the even-dimensional case).

Take the points $(t,t^2,\ldots,t^d)$ at $t=1,\ldots,n$. Pair consecutive
parameters disjointly starting at $1$ if $q$ is even and at $2$ otherwise.
Take any $\lfloor q/2\rfloor$ pairs, adding $1$ when $q$ is odd.
Each resulting parameter set $S$ has size $q$, and
$r_S(t)=\prod_{a\in S}(t-a)$ is nonnegative at all sample parameters,
vanishing there exactly on $S$. The polynomial $t^q-r_S(t)$ has degree
at most $d$, so it is the restriction of an affine function $h_S$ to
the curve. For two distinct sets $S,T$, we have $h_S\ge h_T$ on the
vertices of $S$, strictly at some vertex. Thus $h_S>h_T$ in the interior
of its simplex. The reverse inequality holds in the interior for $T$.
The $\Theta_d(n^{\lfloor q/2\rfloor})$ selected simplices have disjoint
interiors.
\end{proof}

\section{Products with a common interior point}\label{sec:products}

To prove \cref{thm:main} we establish a selection theorem for cones.
It permits arbitrary independent replacements within each color.
We deduce \cref{thm:main,cor:halving,cor:cover} here.
The proof of the product theorem occupies \cref{sec:stable} through
\cref{sec:gap}.

Let $V_1,\ldots,V_q$ be disjoint nonempty finite sets of labels represented
by columns in $\R^q$. Any set of at most $q$ labels is assumed linearly
independent, including labels of the same color. This ensures that even
within a color the dual hyperplanes in \cref{sec:cuts} have the required
intersection properties. For instance, many hyperplanes of just one
color through a vertex could have large total mass in the closed-cell
count. We make no claim that this hypothesis is necessary.
We identify a label with its column. Write
\begin{align*}
 \V\coloneqq\prod_{s=1}^q V_s,\qquad n_s\coloneqq|V_s|,\qquad A\coloneqq\prod_s n_s,\qquad
 d\coloneqq q-1,\qquad \tau\coloneqq\frac{d}{q}.
\end{align*}
Here we allow $q=2$ as well. An element $X=(X_1,\ldots,X_q)\in\V$,
choosing one label per color (a \emph{transversal}), is both a tuple and
a column matrix. Give it weight $\wt(X)\in[0,1]$.
Write $m(B)\coloneqq\sum_{X\in B}\wt(X)$ for $B\subseteq\V$ and $m\coloneqq m(\V)$.
Tuples of positive weight are called targets.
A \emph{box} is a product $Q=\prod_s U_s$ with $U_s\subseteq V_s$.
Call a nonempty box \emph{good} if there exists a single $z\in\R^q$ such that
\begin{align}\label{eq:good}
 X^{-1}z>0\qquad\text{for every }X\in Q .
\end{align}
The inequality is coordinatewise and strict, even for recombinations of
weight zero. A good box may itself have weight zero, so the question is how
much weight one of them can capture. Write $M$ for the maximum of $m(Q)$ over good boxes.

\begin{theorem}[Product selection]\label{thm:product}
For every $q\ge2$ and weights as above,
\begin{align}\label{eq:product}
 m\lesssim_q M^{1/q}A^\tau,\qquad\text{or equivalently}\qquad
 M\gtrsim_q (m/A)^q A .
\end{align}
\end{theorem}

The unit bound on a tuple's weight is essential for this normalization. On a single
tuple of weight $t$, \eqref{eq:product} would require $t\lesssim_q t^{1/q}$.
Positive rescaling of the columns, with tuple weights unchanged, and
a common invertible linear change of coordinates preserve \eqref{eq:good}.
Our proof bounds the loss by a finite induction on at most $q(q-2)$
extra functions in a factorization of the projected volumes.
We do not optimize the dependence on $q$.

For $q=2$, coloring interval endpoints independently red or blue
keeps half the intervals bichromatic in expectation. Applying
\eqref{eq:product} to the retained pairs on the affine line recovers
the unweighted interval selection lemma~\cite[Lemma~2]{NS09}.
This case is proved in \cref{sec:stable}. Our cyclic construction
needs $q\ge3$.

\begin{proof}[Proof of \cref{thm:main} from \cref{thm:product}]
Color the points independently and uniformly with $q$ colors.
A simplex is \emph{colorful}, with one vertex of each color, with
probability $q!/q^q$. Some coloring therefore keeps at least $(q!/q^q)m$
members of $\F$ colorful.
Represent $x$ by $(x,1)$ and give a colorful tuple weight one if its
simplex belongs to $\F$ and zero otherwise. As $A\le n^q$,
\eqref{eq:product} gives a good box of weight $\gtrsim_d m^q/n^{q(q-1)}$.
For a tuple $X$ of the box, the entries of $X^{-1}z$ are positive and sum
to the last coordinate of the common vector $z$. Dividing by that coordinate gives a single point with strictly positive barycentric
coordinates in every simplex of the box.
\end{proof}

\begin{proof}[Proof of \cref{cor:halving}]
The two implications we use are stated together by
Rubin~\cite[Theorem~1.3 and the discussion following it]{Rubin24}.
The first turns selection in dimension $D-1$ into a halving bound
in dimension $D$. The second uses Clarkson--Shor sampling to pass
from halving hyperplanes to $k$-sets for $1\le k\le(n-D)/2$.
Writing $a\coloneqq 1/\beta_{D-1}$, the bounds are
\begin{align*}
 \text{halving hyperplanes}\quad & O_D(n^{D-a}),\\
 \text{$k$-sets}\quad & O_D\big(n^{\lfloor D/2\rfloor}
                         (k+1)^{\lceil D/2\rceil-a}\big).
\end{align*}
By \cref{thm:main} we may take $\beta_{D-1}=D$, even with interiors
required, so both savings are $1/D$. For $k=0$ there is just the
empty set.

For a related sampling argument see Agarwal et al.~\cite[p.~324]{AACS98}.
Under $(u,b)\leftrightarrow\{(x,t):t=u\cdot x-b\}$, counting points
above a hyperplane amounts to counting hyperplanes below its dual
point. Fixing the latter count on the union of the hyperplanes
defines a level.
\end{proof}

In dimension three this reduction would give $O(n^{8/3})$, weaker
than the $O(n^{5/2})$ bound of Sharir, Smorodinsky and
Tardos~\cite[p.~196]{SST01}.

Alon et al.~\cite[Sections~5 and~7]{ABFK92} relate the exponents for
point selection and for meeting almost all simplices in both directions.
We use their greedy argument for the upper bound.

\pagebreak[3]
\begin{corollary}\label{cor:cover}
For $0<\delta\le1/2$, one can meet the interiors of all but at most
$\delta\binom nq$ of the simplices spanned by $S$ using $O_d(\delta^{-d})$
points. For every such $\delta$, there are sets $S$ for which even
closed membership requires $\Omega_d(\delta^{-d})$ points.
\end{corollary}

\begin{proof}
Put $B\coloneqq\binom nq$. Suppose that $s$ simplices remain. As long as at
least $s/2$ of them are left, \cref{thm:main} gives a point meeting the
interiors of $\Omega_d((s/B)^qB)$ of these. Halving the remainder therefore
costs
\begin{align*}
 O_d\Big(\frac{s}{(s/B)^qB}\Big)=O_d\big((B/s)^{q-1}\big)
\end{align*}
points. Summing over $s=B,B/2,B/4,\ldots$ while $s>\delta B$ gives a geometric
series dominated by its last term, which is $O_d(\delta^{-(q-1)})$. This is
the upper bound, also when $\delta B<1$.

For the converse apply \cref{prop:example} with $n$ sufficiently large
in terms of $d,\delta$ and $m=\lceil 2\delta B\rceil$. At least $m/2$ of
these $m$ simplices must be hit. Each point meets only $O_d(\delta^q B)$
of them, so $\Omega_d(\delta B/(\delta^qB))=\Omega_d(\delta^{-d})$ points are
needed.
\end{proof}

\subsection{From bounded matrices to good boxes}\label{sec:cubes}

We will use the following observation twice. Apply one invertible
linear map to all columns and multiply each label by a positive
scalar depending only on that label. Suppose that on a family of
tuples of weight $m_0$ the resulting matrices $B$ satisfy
\begin{align*}
 \max_{i,j}|B_{ij}|\le C,\qquad |\det B|\ge c>0 .
\end{align*}
Then $M\gtrsim_{q,C,c}m_0$. Indeed these matrices belong to a compact
set. Around each $B_0$ in the set take an open axis-parallel cube
so small that $B^{-1}B_0\ind>0$ throughout it, where $\ind$ is the
all-ones vector. Take a finite subcover and keep a cube carrying a
constant fraction of the weight.

In each color retain all labels occurring in the chosen tuples.
Every recombination stays in the cube, since a column depends only
on its own label. The vector $B_0\ind$ works on the whole product
in the new coordinates. Undoing the linear map gives the desired
common vector in the original coordinates.

\subsection{Testing the location of an intersection}\label{sec:dual}

To a tuple of columns we associate $q$ points. Each point depends
on just $d$ of the columns, which will allow us to study the effect
of replacing one label at a time.

Choose $v\in\R^q$ outside the span of any $d$ input columns. Work in
the affine space
\begin{align*}
 \mathcal A=\{p\in(\R^q)^*:p(v)=-1\}.
\end{align*}
A label $X_j$ gives the hyperplane $H_j=\{p\in\mathcal A:p(X_j)=0\}$.
Any $d$ distinct input columns, even from one color, form a basis with
$v$. Thus their hyperplanes meet in exactly one point. No $q$
distinct hyperplanes meet, since their columns already form a basis.

Write $F(X)\coloneqq \det X$. For a tuple $X$, let $p_i$ be the intersection of the hyperplanes
other than $H_i$. To evaluate $p_i$ at a vector $U$, expand $U$ in
the basis obtained by replacing $X_i$ by $v$. The functional $p_i$
vanishes on every other basis vector and takes value $-1$ on $v$.
Thus only the coefficient of $v$ matters. Writing
\begin{align*}
 \phi_i(U)\coloneqq\det X[i\leftarrow U],\qquad
 g_i\coloneqq\phi_i(v),
\end{align*}
we obtain by Cramer's rule
\begin{align}\label{eq:evaluation}
 p_i(U)=-\phi_i(U)/g_i .
\end{align}
In particular, $F(X)=-g_i p_i(X_i)$. Once we know the sign of $g_i$,
the sign of $F$ follows from the side of $H_i$ containing $p_i$.

For a \emph{fixed} $U$, both determinants in \eqref{eq:evaluation}
omit $X_i$. Thus to locate $p_i$ relative to a bounded list of affine
tests we need only determinant signs on the $d$ defining colors.
Indeed, $p(W)+c=p(W-cv)$ in this chart. If the expression can vanish,
use $p(W)+c\pm\epsilon$ instead. On the finite set of possible intersections,
a sufficiently small $\epsilon>0$ removes all ties, and the two signs
recover the original three outcomes. This includes membership in
a closed simplex.

\paragraph{Proof plan for \cref{thm:product}.}
We start with the case in which the $q$ points form a simplex of
bounded shape after a change of coordinates (\cref{sec:stable}).
A count of grid cubes gives the desired exponent. For the
general case we need two tools, a cover for determinant signs
(\cref{sec:cuts}) and a selection bound when there is little
cancellation in the determinant (\cref{sec:local}).
We then reduce to the first case by merging factors of projected
volumes (\cref{sec:extremal}). Each merge uses two estimates about
intersections (\cref{sec:cofactors,sec:transfer}) and a comparison
on a line (\cref{sec:gap}).

\section{When projected volumes have stable ratios}\label{sec:stable}

We give a condition on the projections under which the dual points
$p_1,\ldots,p_q$ form a simplex of bounded shape in one coordinate
system for all tuples. Its size can still vary arbitrarily. We will
choose a few grid cubes of different sizes near the dual points. Each
cube supplies an origin and a scale.

For a generic $v$ as in \cref{sec:dual}, let $\pi$ be the quotient by
$\langle v\rangle$, identified with $\R^d$. Set
\begin{align*}
 D_s(X)\coloneqq|\det(\pi X_1,\ldots,\widehat{\pi X_s},\ldots,\pi X_q)|.
\end{align*}
A hat omits a column. Up to a common factor, $D_s=|g_s|$.
Suppose that, after positive rescaling of individual labels, for some
$K\ge1$ and $c_1,\ldots,c_q>0$,
\begin{align}\label{eq:stable}
 K^{-1}c_s\le D_s(X)\le Kc_s\qquad(X\in\V,\ s\in[q]).
\end{align}
The constants $c_s$ can be arbitrarily far apart.

\pagebreak[3]
\begin{proposition}\label{prop:stable}
Under \eqref{eq:stable}, \cref{thm:product} holds with a constant
depending only on $q,K$.
\end{proposition}

When $q=2$ we can always arrange \eqref{eq:stable}. Indeed, the
projection is one-dimensional, and we may rescale each label to
have projected length one.

\begin{proof}[Proof of \cref{prop:stable}]
\emph{Normalizing the projection.} We first arrange that every projected column is bounded and every
projected volume is bounded above and away from zero. All bounds in
this proof may depend on $q,K$.

Multiplying the labels of color $s$ by $c_s$ changes every projected
volume except $D_s$. Doing this for all colors brings the new volumes
to a common scale, since
\begin{align*}
 D_s(X)\prod_{j\ne s}c_j\asymp_K\prod_j c_j .
\end{align*}
Such positive rescalings preserve every good box. Fix a reference
tuple $Y$ and use $\pi Y_1,\ldots,\pi Y_d$ as a basis. This divides
each volume by the new $D_q(Y)$, so they are all comparable to one.

Cramer's rule now bounds the coordinates of $\pi Y_q$ as well.
To see why the same holds for an arbitrary label $X_j$, use the
basis of all reference projections \emph{except} $\pi Y_j$. The
coefficient of $\pi Y_i$ for $i\ne j$ has absolute value
\begin{align*}
 \frac{D_i(Y[j\leftarrow X_j])}{D_j(Y)}\asymp 1 .
\end{align*}
Thus $\pi X_j$ is a bounded linear combination of reference
projections, each bounded in the coordinates given by the first
$d$ of them.

\paragraph{Distances between the vertices.}
Choose the last coordinate so that $v=e_q$. Each $X_i$ has the form $(u_i,h_i)$ with $u_i\coloneqq\pi X_i$.
Identify $p\in\mathcal A$ with its first $d$ coordinates, so
$p(X_i)=p\cdot u_i-h_i$. Every matrix of $d$ normals from distinct
colors and its inverse are bounded. In particular, at any point $p$,
\begin{align*}
 \norm{p-p_j}\asymp\max_{i\ne j}|p(X_i)|.
\end{align*}
For $i\ne j$, all but one of the evaluations at $p_i$ on the right
vanish. By \eqref{eq:evaluation} the remaining one has magnitude
$|F(X)|/D_i(X)$. Thus
\begin{align*}
 \norm{p_i-p_j}\asymp\delta,\qquad \delta\coloneqq |F(X)|.
\end{align*}

\paragraph{The coordinates we need.}
An origin $z$ and scale $a>0$ work for $X$ if for some $j$
\begin{align}\label{eq:cube-scale}
 \norm{z-p_j}\lesssim a,\qquad a\lesssim\delta .
\end{align}
Apply to every label the common invertible linear map on $\R^q$
\begin{align*}
 (u,h)\longmapsto\Big(u,\frac{z\cdot u-h}{a}\Big),
\end{align*}
which replaces $h_i$ by $z(X_i)/a$, and divide column $j$'s label by
$\max\{1,|z(X_j)|/a\}$. Let $i\ne j$. Since $p_j(X_i)=0$ and
$p_i(X_j)=0$, we have
\begin{align*}
 |z(X_i)|\lesssim\norm{z-p_j}\lesssim a,\qquad
 |z(X_j)|\lesssim\norm{z-p_i}\lesssim\delta .
\end{align*}
The first bound controls every column except the $j$th, which is bounded
after the division. By the second, the determinant keeps magnitude
\begin{align*}
 \frac{\delta}{\max\{a,|z(X_j)|\}}\gtrsim1 .
\end{align*}
All entries and the inverse are therefore bounded, so for fixed $z,a,j$,
\cref{sec:cubes} gives a good box carrying a constant fraction of the
weight they handle.

\paragraph{A cube around the vertices.}
We use half-open cubes from a common translate of the dyadic grids. Their
sides are powers of two, and any two of them are nested or disjoint. For a
tuple $X$ let $\ell(X)$ be the diameter of
$\{p_1,\ldots,p_q\}$ and $s(X)$ the power of two with
\begin{align*}
 2d\ell(X)\le s(X)<4d\ell(X).
\end{align*}
Translate the grids by a uniform vector in $[0,S)^d$, where $S$ is the
largest $s(X)$. In each coordinate, the grid of side $s(X)$ separates the
$q$ points with probability at most $\ell(X)/s(X)\le1/(2d)$. With
probability at least $1/2$ they all lie in one of its cubes, which we call
$T(X)$. Fix a translate for which $T(X)$ exists on a family $\mathcal G$
of tuples of weight at least $m/2$.

\paragraph{Marking cubes.}
Let $\nu_j$ be the law of $p_j$ under independent uniform labels. It
depends only on the $d$ colors other than $j$. Put
\begin{align*}
 \rho\coloneqq\frac mA,\qquad
 \kappa\coloneqq\Big(\frac{\rho}{4q}\Big)^d .
\end{align*}
Consider the finitely many cubes that contain a dual point of some tuple
and have side between the smallest and the largest $s(X)$. Visit them in
order of increasing side. For each cube $T$ let $R_T$ be the part of $T$
outside all marked cubes properly contained in $T$, and mark $T$ if
\begin{align*}
 g_T\coloneqq\sum_{j=1}^q\nu_j(R_T)\ge\kappa .
\end{align*}
The sets $R_T$ of the marked cubes are disjoint, so at most $q/\kappa$
cubes are marked.

Suppose that for $X\in\mathcal G$ some marked cube $T'\subseteq T(X)$
contains a vertex $p_j$. Its center $z$ and its diameter $a$ satisfy
\begin{align*}
 \norm{z-p_j}\le a\le\sqrt d s(X)\lesssim\ell(X)\lesssim\delta,
\end{align*}
which is \eqref{eq:cube-scale}. We say that $X$ is \emph{served}.

\paragraph{Tuples that are not served.}
Let $X\in\mathcal G$ not be served. Then $T(X)$ is unmarked. Let $T$ be the
largest cube such that $T$ and all cubes between $T(X)$ and $T$ are
unmarked. A marked cube inside $T$ containing some $p_j$ would be contained
in $T(X)$ or lie between $T(X)$ and $T$. Neither is possible, and hence
\begin{align}\label{eq:unserved}
 p_j(X)\in R_T\qquad(j\in[q]).
\end{align}
For fixed $T$, let $E_T$ be the set of all $X\in\V$ satisfying
\eqref{eq:unserved}. Its projection omitting color $j$ has measure at most
$\nu_j(R_T)$ under the uniform law on the other $d$ colors. The discrete
Loomis--Whitney inequality~\cite{LW49} bounds a set by its $q$
projections of this kind,
\begin{align*}
 \mu(E_T)\le\prod_{j=1}^q\nu_j(R_T)^{1/d}
 \le g_T^{q/d}=g_T\cdot g_T^{1/d}\le\kappa^{1/d}g_T,
\end{align*}
where $\mu$ is the uniform law on $\V$. The last step uses that $T$ is
unmarked.

The sets $R_T$ are disjoint for the different cubes $T$ arising here.
Indeed, suppose that $T'\subsetneq T$ are two of them. By maximality the
next larger cube containing $T'$ is marked. It is properly contained in
$T$, since $T$ is unmarked, so $R_T$ misses $T'$. Summing over $T$ gives
\begin{align*}
 \mu\{X\in\mathcal G:X\text{ is not served}\}
 \le\kappa^{1/d}\sum_T g_T\le q\kappa^{1/d}=\frac\rho4 .
\end{align*}

Since tuple weights lie in $[0,1]$, the tuples in $\mathcal G$ that are not
served have weight at most $A\rho/4=m/4$. The served tuples have weight at
least $m/4$. There are at most $q\cdot q/\kappa=O_q(\rho^{-d})$ choices of
a marked cube and an index $j$. One of them handles weight
$\gtrsim_q m\rho^d=A\rho^{d+1}$, as required.
\end{proof}

\section{Cuttings and determinant signs}\label{sec:cuts}

A determinant sign can be read from the position of an intersection
relative to one hyperplane. We subdivide the space of intersections
into simplices. If the hyperplane misses a simplex, we know its side
throughout that simplex. Otherwise, for a tuple with intersection
in the simplex, all the hyperplanes in the test
meet the simplex, and we can restrict every color before trying again.

\subsection{Controlling the conflict masses by sampling}

Chazelle~\cite[Section~3]{Cha93} refines simplices in successive
cuttings. In the vertex-sensitive cutting bound stated by Chan, Cheng and
Zheng~\cite[Lemma~5.2]{CCZ23}, the arrangement vertices inside a simplex
control the number of subsimplices needed to refine it.

We can afford a logarithmic factor in the number of cells.
It will be absorbed by a strict inequality of exponents both here
and in \cref{sec:gap}. A hyperplane \emph{conflicts} with a closed
simplex if it meets it, even on its boundary. Write $b_\Delta$ for
the total mass of the hyperplanes conflicting with $\Delta$.

\begin{lemma}[Cutting]\label{lem:refine}
Let a finite list of affine hyperplanes in dimension $p\ge1$ have positive masses
of sum $p+1$, with at most $p$ hyperplanes through any point.
For $0<h\le h_p$ sufficiently small, suppose each mass is at most $h^2$.
Any closed $p$-simplex can be subdivided into a family $\mathcal C$
of interior-disjoint closed $p$-simplices with
\begin{align}\label{eq:count}
 |\mathcal C|\lesssim_p (h^{-1}\log(1/h))^p,\qquad
 \max_{\Delta\in\mathcal C} b_\Delta\le h .
\end{align}
\end{lemma}

\begin{proof}
Draw $N\coloneqq\lceil C_p h^{-1}\log(1/h)\rceil$ hyperplanes independently
in proportion to their masses and cut the simplex by them. We triangulate
the resulting regions using a fixed order of all vertices. Each region is
coned from its first vertex to its facets missing that vertex, which are
triangulated recursively. An output simplex thus comes from a chain of faces
\begin{align*}
 G_p\supset G_{p-1}\supset\cdots\supset G_0=\{w\},
\end{align*}
where $G_p$ is a region, and its corners are the first vertices of
$G_p,\ldots,G_0$.

\emph{Counting the simplices.}
Every vertex $w$ lies on $p$ independent hyperplanes among the $N$ drawn ones
and the $p+1$ facets of the original simplex, so there are $O_p(N^p)$
vertices. Fix $w$. At most $p$ input hyperplanes and at most $p$ original
facets contain it. A face containing $w$ is determined by its position,
in $\{-,0,+\}$, relative to these hyperplanes, since relative to all others
it lies on the same side as $w$. Hence at most $3^{2p}$ faces contain $w$,
and $O_p(1)$ chains end at $w$. Altogether
\begin{align*}
 |\mathcal C|\lesssim_p N^p\lesssim_p(h^{-1}\log(1/h))^p .
\end{align*}

\emph{Bounding the conflict mass.}
Each of the $p+1$ corners of an output simplex is the solution of $p$
equations. The simplex is therefore specified by original facets and at most
\begin{align*}
 b\coloneqq p(p+1)
\end{align*}
positions in the sequence of draws, with $O_p(N^b)$ possible
specifications. Fix one, expose only the draws at its positions, and let
$\Delta$ be the simplex they define.

Suppose that $b_\Delta>h$. A hyperplane that meets $\Delta$ but not its
interior passes through a corner. At most $p$ hyperplanes pass through each
corner, and each has mass at most $h^2$. The hyperplanes meeting the interior
thus have total mass at least
\begin{align*}
 b_\Delta-p(p+1)h^2>h-bh^2\ge\frac h2
\end{align*}
for small $h$. If $\Delta$ occurs in the subdivision, none of the other
draws meets its interior. There are at least $N-b$ of them, and the total
mass is $p+1$, so this has probability at most
\begin{align*}
 \Big(1-\frac h{2(p+1)}\Big)^{N-b}
 \le\exp\Big(-\frac{(N-b)h}{2(p+1)}\Big).
\end{align*}
A union bound over the specifications shows that some $\Delta$ with
$b_\Delta>h$ occurs with probability at most
\begin{align*}
 O_p(N^b)\exp\Big(-\frac{(N-b)h}{2(p+1)}\Big)<1 .
\end{align*}
Here we choose $C_p$ large, which makes the exponential smaller than any
prescribed power of $h$, and then $h$ small. Some outcome of the draws
satisfies both bounds in \eqref{eq:count}.
\end{proof}

\subsection{Covering a product by boxes of fixed sign}

For a box $Q$ on $s$ classes let $\mu(Q)$ denote its probability under
independent uniform labels from these classes. For $0<\sigma<1$ we
charge the box $\mu(Q)^\sigma$. Write $\mu_Q$ for the uniform law on $Q$.
If boxes $Q'$ cover $Q$, then $\mu(Q')=\mu(Q)\mu_Q(Q')$ and
\begin{align}\label{eq:costrule}
 \sum_{Q'}\mu(Q')^\sigma=\mu(Q)^\sigma\sum_{Q'}\mu_Q(Q')^\sigma .
\end{align}
The cost of a cover inside $Q$ can therefore be computed with the marginals
of $Q$ itself.

\pagebreak[3]
\begin{lemma}[Sign cover]\label{lem:signs}
Consider a list of $l$ determinants on $s$ colors, with any remaining
columns fixed. Each test may assign its own vector to each label.
Suppose every determinant is nonzero on every transversal.
For $1-1/s<\sigma<1$ there is a cover by boxes on each of which
all signs are fixed, with
\begin{align}\label{eq:signs}
 \sum_Q\mu(Q)^\sigma\lesssim_{q,l,\sigma}1 .
\end{align}
\end{lemma}

\begin{proof}
We induct on $s$. For $s=1$ we group the labels by their sign patterns,
which gives at most $2^l$ boxes. Let $s\ge2$. It suffices to find a cover of
cost $C=C(s,\sigma)$ for a single test. Given a cover for the first tests, we
apply this to the next test inside each of its boxes $Q$. By
\eqref{eq:costrule} the new boxes $Q'$ satisfy
\begin{align*}
 \sum_Q\sum_{Q'\subseteq Q}\mu(Q')^\sigma
 \le C\sum_Q\mu(Q)^\sigma,
\end{align*}
so $l$ tests cost at most $C^l$.

\emph{Preparing the test.}
Consider one determinant $F$. Its fixed columns are independent, because $F$
does not vanish. We take the quotient by their span and obtain a determinant
in $\R^s$, up to a fixed nonzero factor. A small perturbation of the vectors
makes any $s$ distinct labels independent, even within a color, and
preserves the finitely many strict signs. We use the chart of
\cref{sec:dual} with $s$ in place of $q$, so that
\begin{align}\label{eq:lastfactor}
 F(X)=-g_s(X)p_s(X_s),
\end{align}
where $g_s$ and the point $p_s$ depend only on the first $s-1$ colors.

Let $h>0$ be small in terms of $s,\sigma$, to be fixed below, and let $n_j$
be the number of labels of color $j$. Suppose first that $n_j<h^{-2}$ for
some $j$. For each label of color $j$ we fix it and use the induction
hypothesis on the other $s-1$ colors. Restoring the label multiplies the cost
by $n_j^{-\sigma}$, and the total is
\begin{align*}
 O_{s,\sigma}(n_j\cdot n_j^{-\sigma})
 =O_{s,\sigma}(h^{-2(1-\sigma)}).
\end{align*}

Otherwise give each label of color $j$ the mass $1/n_j\le h^2$. The $s$
colors have total mass $s$, and at most $s-1$ hyperplanes pass through any
point. We apply \cref{lem:refine} in dimension $s-1$ to a simplex containing
all possible points $p_s$. For a tuple with $p_s\in\Delta$ there are two
cases, according to whether $H_s$ meets the cell $\Delta$.

\emph{The last hyperplane misses the cell.}
Fix a cell $\Delta$. By \cref{sec:dual}, whether $p_s\in\Delta$ and the sign
of $g_s$ are decided by boundedly many nonvanishing determinant tests on the
first $s-1$ colors. By induction these colors have a cover of cost
$O_{s,\sigma}(1)$ by boxes $P$ on which all these tests are constant. Keep
those with $p_s\in\Delta$, and let
\begin{align*}
 V_\Delta^{\pm}\coloneqq
 \{Y\in V_s:\pm p(Y)>0\text{ for all }p\in\Delta\}.
\end{align*}
By \eqref{eq:lastfactor} the sign of $F$ is constant on each box
$P\times V_\Delta^+$ and $P\times V_\Delta^-$. These boxes contain every
tuple with $p_s\in\Delta$ and $H_s\cap\Delta=\varnothing$. Their cost over
all cells is at most
\begin{align*}
 2\sum_\Delta\sum_P\mu(P)^\sigma
 \lesssim_{s,\sigma}|\mathcal C|\lesssim_{s,\sigma,h}1,
\end{align*}
where $\mu(P)$ refers to the first $s-1$ colors.

\emph{The last hyperplane meets the cell.}
The hyperplanes $H_1,\ldots,H_{s-1}$ contain $p_s$, so now all $s$
hyperplanes meet $\Delta$. The tuple belongs to
\begin{align*}
 Q_\Delta\coloneqq\prod_{j=1}^s
 \{Y\in V_j:\text{the hyperplane of }Y\text{ meets }\Delta\}.
\end{align*}
Each factor has mass at most $b_\Delta\le h$, so $\mu(Q_\Delta)\le h^s$.
By \eqref{eq:count},
\begin{align*}
 \sum_\Delta\mu(Q_\Delta)^\sigma
 \le|\mathcal C|h^{s\sigma}
 \lesssim_s h^{s\sigma-(s-1)}\log^{s-1}(1/h).
\end{align*}
The exponent $s\sigma-(s-1)$ is positive since $\sigma>1-1/s$. We now fix
$h=h(s,\sigma)$ so small that the sum is at most $1/2$.

\emph{Repeating the step.}
One step covers the product by boxes of constant sign, of cost at most some
$D=D(s,\sigma)$, and by the boxes $Q_\Delta$, of cost at most $1/2$. We
repeat it inside every nonempty $Q_\Delta$ with the marginals of $Q_\Delta$.
By \eqref{eq:costrule} the boxes left after $t$ steps have cost at most
$2^{-t}$. The boxes of constant sign found in the next step therefore cost at
most $D2^{-t}$. Every side of $Q_\Delta$ is strictly smaller than the
previous one because $h<1$, so the process ends. The total cost is at most
\begin{align*}
 \sum_{t\ge0}D2^{-t}=2D,
\end{align*}
which proves \eqref{eq:signs}.
\end{proof}

\section{Local selection by diagonal scaling}\label{sec:local}

We can now control the signs of determinants on fewer than $q$ colors.
For the full determinant we need a different estimate. On a box
of fixed orientation we will find coordinates as in \cref{sec:cubes}
by expanding the determinant into a bounded number of terms of one
sign. The same proof will allow some cancellation, a feature we
need in \cref{sec:cofactors}.

\subsection{Enclosures and vertex terms}

Our determinant tests use one variable column from each of a subset
of the colors and fixed columns in all remaining positions. We call
such a test \emph{proper} if at least one column is fixed. A determinant in a
quotient space can equivalently be taken in the original space by adjoining
a basis for the subspace we quotient out, up to a fixed nonzero factor.

The next argument uses the separation principle of Goodman, Pollack
and Wenger in homogeneous coordinates. For the affine characterization
see Pach~\cite[Theorem~2.4]{Pach98}. Here we need enclosures for
several determinants at once.

\begin{lemma}[Enclosures]\label{lem:enclose}
Suppose each of a list of $r$ determinants has a fixed strict sign on
a nonempty box. The participating columns in each color can be enclosed in a
compact polytope with $O_{q,r}(1)$ vertices so that all the signs hold
on the product of the polytopes.
\end{lemma}

\begin{proof}
For one determinant let $K_j$ be the convex hull of the labels in
column $j$, a singleton for a fixed column. Its strict sign persists
on $\prod_j K_j$ by multilinearity. For every sign pattern $\varepsilon$
we have
\begin{align*}
 0\notin\conv\bigg(\bigcup_{j=1}^q\varepsilon_j K_j\bigg).
\end{align*}
Indeed, grouping a convex combination giving zero by column would
give a nontrivial dependence among representatives of the $K_j$.

By strict separation there is a linear functional $\ell_\varepsilon$ with
\begin{align*}
 \varepsilon_j\ell_\varepsilon(Y)\ge1\qquad(Y\in K_j,\ j\in[q]).
\end{align*}
We impose these inequalities for every sign pattern and every determinant,
and intersect with a large cube containing all labels. This encloses each
color in a polytope with boundedly many defining inequalities, and hence
with boundedly many vertices.

The signs persist on the product of these polytopes. Suppose that
$\sum_jt_jY_j=0$ for some choice of $Y_j$ in them, and let $\varepsilon_j$ be
the sign of $t_j$. Then
\begin{align*}
 0=\sum_jt_j\ell_\varepsilon(Y_j)\ge\sum_j|t_j| ,
\end{align*}
so all $t_j$ vanish. The determinant is therefore nonzero on the whole
product, which is connected, and its sign is constant.
\end{proof}

In any given enclosures fix one convex representation
$X_j=\sum_a c_{ja}(X_j)P_{ja}$ of each label by the vertices of its
polytope. A \emph{vertex term} of $F$ includes its coefficients,
\begin{align*}
 \det(P_{1a_1},\ldots,P_{qa_q})\prod_{j=1}^q c_{ja_j}(X_j).
\end{align*}
We use the same convention for proper determinants. We now choose one scale for many of these expansions.

\subsection{Sharing a scale among many tuples}

A separate change of scale for each tuple would tell us little about
recombinations. We need one scale that works on a substantial part
of the weight. Here $H_{I,I}$ denotes the submatrix on rows and
columns in $I\subseteq[q]$.

\pagebreak[3]
\begin{lemma}[Common diagonal scaling]\label{lem:scaling}
Let the $j$th column of a real $q\times q$ matrix $H$ depend only on
the $j$th of $q$ independent finite random variables. Give each outcome
a weight $f\in[0,1]$ of mean $\rho>0$. Wherever $f>0$, suppose
\begin{align*}
 |\det H|\ge c>0,\qquad
 |\det H_{I,I}|\le C\quad(\varnothing\ne I\subseteq[q]).
\end{align*}
There is a single positive diagonal matrix $W$ and a set of outcomes
$E$ with $\E[f\ind_E]\gtrsim_q\rho^q$ on which the entries
of $W^{-1}HW$ are bounded in terms of $q,C$ and those of its inverse
in terms of $q,C,c$.
\end{lemma}

For a single matrix, two known facts give the required scale.
Lin and Sturmfels~\cite[Corollary~8]{LS09} bound cycle products in
terms of the principal minors. By the Fiedler--Pt\'ak criterion
\cite[p.~1]{Ser13}, a nonnegative matrix can be scaled by diagonal
similarity to have entries at most one if and only if its cycle
products are at most one. Apply this to the absolute entries divided
by a sufficiently large constant. We include a direct proof.

\begin{proof}
Give the directed edge $j\to i$ the weight $|H_{ij}|$. For a positive diagonal
matrix $W=\diag(w_1,\ldots,w_q)$,
\begin{align*}
 (W^{-1}HW)_{ij}=H_{ij}\frac{w_j}{w_i},
\end{align*}
so a diagonal similarity does not change the product of the weights along a
cycle.

\emph{Bounding cycles.}
We show that wherever $f>0$, every simple cycle has weights of geometric mean
at most some $D=D(q,C)\ge1$. We use induction on the length. Loops have
weight at most $C$. Suppose that $B\ge\max\{1,C\}$ bounds the means for all
lengths below $k$, and let a $k$-cycle have mean $R>B$. After a diagonal
similarity all its edges have weight $R$. Any other edge between its vertices
closes a shorter cycle with $a\le k-2$ edges of the $k$-cycle, so its weight
is at most
\begin{align*}
 \frac{B^{a+1}}{R^a}\le B .
\end{align*}
Now expand the principal minor on these $k$ vertices, which is at most $C$ in
absolute value. One term is the $k$-cycle, of magnitude $R^k$. Each of the
other $k!-1$ terms uses at least one other edge. Hence
\begin{align*}
 R^k\le C+(k!-1)BR^{k-1}\le k!BR^{k-1},
\end{align*}
and $R\le k!B$. This completes the induction.

\emph{Rounding by sampling.}
Put $b_{ij}\coloneqq|H_{ij}|/D$. Wherever $f>0$, every product of these
weights along a simple cycle is at most one. We replace each weight by one of
a short list of values and want to keep this property.

Work under the product law of the columns, without conditioning on $f>0$. For
each edge draw
\begin{align*}
 N\coloneqq\lceil C_q/\rho\rceil
\end{align*}
independent samples of its weight $b=b_{ij}$, independently of the matrix and
of all other edges. Let $\widehat b$ be the least sample that is at least $b$,
or the maximum of the support of $b$ if there is none. For any fixed
threshold $t$,
\begin{align}\label{eq:round}
 \Pr\{b\le t<\widehat b\}\le\frac1{N+1}.
\end{align}
Indeed, on this event $b$ is the unique largest value at most $t$ among $N+1$
exchangeable draws.

Round one edge $j\to i$ at a time and consider a simple cycle through it. The
other edges of the cycle leave vertices different from $j$. Their current
weights depend only on other columns and on their own samples, so their
product is independent of $b_{ij}$ and its samples. If this product is zero,
the cycle keeps product zero. If it is positive, let $t$ be its reciprocal.
The cycle product passes from at most one to more than one exactly when
$b_{ij}\le t<\widehat b_{ij}$. By \eqref{eq:round} this has probability at most
$1/(N+1)$.

There are $O_q(1)$ pairs of a cycle and a rounding step. Since $f\le1$, the
outcomes on which some cycle product ever passes one carry expected weight
\begin{align*}
 O_q(1/N)\le\frac\rho2
\end{align*}
for $C_q$ large. We fix samples for which this bound holds. On the remaining
outcomes with $f>0$, of expected weight at least $\rho/2$, all rounded cycle
products are at most one.

\emph{Counting scales.}
Fix a remaining outcome. Let $w_i$ be the largest product of rounded weights
along a walk ending at $i$, where the empty walk has product one. Removing a
cycle from a walk does not decrease its product, so the maximum exists and is
attained by a simple path. Appending the edge $j\to i$ to a walk gives
\begin{align*}
 w_i\ge\widehat b_{ij}w_j\ge b_{ij}w_j=\frac{|H_{ij}|}Dw_j .
\end{align*}
Thus $W=\diag(w_1,\ldots,w_q)$ bounds the entries of $W^{-1}HW$ by $D$. Since
$|\det H|\ge c$, the adjugate formula bounds those of its inverse.

It remains to count the matrices $W$. For each $w_i>1$ take a shortest
maximizing walk ending at $i$ and let $j\to i$ be its last edge. Its initial
part is maximizing at $j$, so
\begin{align*}
 w_i=\widehat b_{ij}w_j ,
\end{align*}
and the shortest maximizing length at $j$ is smaller than at $i$. The chosen
edges therefore form a forest whose roots have value one, and this forest with
its at most $q-1$ rounded weights determines $W$. There are $O_q(1)$ forests
and at most $N+1$ values per edge. One matrix $W$ works on outcomes of
expected weight
\begin{align*}
 \gtrsim_q\frac\rho{N^{q-1}}\gtrsim_q\rho^q .
\end{align*}
\end{proof}

\subsection{Recovering an entire box}

We combine the common scale with \cref{sec:cubes}. The result bounds the
weight of tuples whose determinant has little cancellation.

\begin{lemma}[Bounded cancellation]\label{lem:local}
Let $Q$ be a box of size $A_0$, and fix enclosures with at most $v$ vertices per
color and convex representations as above. Suppose that on a subfamily
of total weight $m_0$, every vertex term of $F$ is at most $K|F(X)|$
in absolute value. Then
\begin{align*}
 m_0\lesssim_{q,v,K} M^{1/q} A_0^\tau .
\end{align*}
In particular $m(Q)\lesssim_q M^{1/q}|Q|^\tau$ on a box of fixed strict
orientation.
\end{lemma}

\begin{proof}
Assume $m_0>0$. On each tuple choose a vertex term of largest
magnitude, breaking ties arbitrarily. Keep weight at least $m_0/v^q$
with a common choice of vertices $P=(P_1,\ldots,P_q)$.
Write $T_a$ for a vertex term, $a_*$ for the winning index and
$\gamma_j$ for the coefficient of $P_j$ in $X_j$.
Since the terms sum to $F(X)\ne0$,
$T_{a_*}=\det P\prod_j\gamma_j\ne0$. Use the matrix
\begin{align*}
 H\coloneqq P^{-1}X\diag(\gamma_1,\ldots,\gamma_q)^{-1},
\end{align*}
setting a column to zero on unused labels with $\gamma_j=0$.

On retained tuples we compute the principal minors of $H$. The minor
$\det H_{I,I}$ is the determinant of $H$ after replacing its columns outside
$I$ by identity columns. In the original basis this replaces $X_j$ by its
winning part $\gamma_jP_j$ for $j\notin I$. Expanding the remaining columns
gives
\begin{align*}
 \det H_{I,I}
 =\sum_{a:a_{I^c}=(a_*)_{I^c}}\frac{T_a}{T_{a_*}}.
\end{align*}
Every summand has magnitude at most one, so all principal minors
are bounded by $v^q$. The cancellation hypothesis gives
$|\det H|=|F(X)/T_{a_*}|\ge1/K$.

Draw labels independently in $Q$. The weights restricted to the
retained tuples have mean $\rho\ge m_0/(v^q A_0)$.
By \cref{lem:scaling} one $W$ bounds $W^{-1}HW$ on such tuples
of total weight $\gtrsim_q A_0\rho^q$.
This uses the common linear map $W^{-1}P^{-1}$ and positive
column factors $w_j/\gamma_j$ on the labels used.
Since the determinant magnitude stays at least $1/K$,
\cref{sec:cubes} yields $M\gtrsim_{q,v,K}A_0\rho^q$, as required.

For the fixed-orientation assertion, apply \cref{lem:enclose} to
$F$. The vertex terms have the same weak sign, so $K=1$ suffices
on the whole box.
\end{proof}

\section{Reducing the number of factors}\label{sec:extremal}

Rescaling a label in color $h$ changes every projected volume $D_s$,
$s\ne h$, by the same factor. We will write these volumes, up to
bounded factors, as products of functions of individual labels.
If the same function of $X_h$ occurs in every $D_s$ with $s\ne h$,
one rescaling removes it. We induct on the number of distinct
functions beyond the first in each color.

By the two-color case of \cref{prop:stable} we may take $q\ge3$.
Fix $1-1/d<\sigma<\tau$ as a function of $q$ and put
$\alpha\coloneqq\tau-\sigma>0$. Assume $m>0$. Throughout the proof
$M$ may be any upper bound on the weight of a good box. Our aim is
to bound
\begin{align}\label{eq:ratio}
 L\coloneqq\frac{m}{M^{1/q} A^\tau}
\end{align}
in terms of $q$ alone.

\paragraph{Restricting the product.}
Let $\mu\coloneqq \prod_h\mu_h$ be the law of independent uniform labels
and $\lambda(X)\coloneqq \wt(X)/m$ the law of a random target. A restriction
to a box $Q$ of positive weight conditions both laws on $Q$ and
updates $m,A,n_h$. We keep $M$ unchanged, since every good box in
$Q$ was good in the original product. Thus \eqref{eq:ratio} becomes
\begin{align*}
 L_Q=\frac{m(Q)}{M^{1/q}|Q|^\tau}
 =L\frac{\lambda(Q)}{\mu(Q)^\tau}.
\end{align*}
In particular, if boxes $Q$ cover an event $E$ of positive target
probability, then
\begin{align*}
 \lambda(E)\le\sum_Q\lambda(Q)
 \le \frac{\max_Q L_Q}{L}\sum_Q\mu(Q)^\tau .
\end{align*}
A cover of bounded cost therefore gives a box retaining a constant
fraction of $L$ whenever $\lambda(E)$ is bounded below.

We can also restrict to a box maximizing $L_Q$. Its ratio is at
least $L$, and in the restricted product we have
\begin{align}\label{eq:boxlaw}
 \lambda(Q)\le\mu(Q)^\tau\qquad\text{for every box }Q,
\end{align}
trivially when $m(Q)=0$ and otherwise because a further restriction
cannot increase the ratio.

Maximizing a density ratio over a restricted product also appears
in Pach's proof~\cite[Theorem~2.3]{Pach98}. Here we allow unequal
sides and need the precise power $\tau$ for every subsequent box.

\paragraph{The largest label mass.}
The cutting in \cref{sec:transfer} needs every label to have small
mass. This holds automatically when $L$ is large.

\begin{lemma}[Largest label mass]\label{lem:mass}
Every product with $m>0$ satisfies
\begin{align*}
 \max_h\frac1{n_h}\lesssim_q L^{-q}.
\end{align*}
The same holds on every box $Q$ of positive weight, with $L_Q$ and the
side sizes of $Q$.
\end{lemma}

\begin{proof}
On a box $Q$ of fixed strict orientation, \cref{lem:local} gives
\begin{align*}
 \lambda(Q)=\frac{m(Q)}m\lesssim_q\frac{M^{1/q}|Q|^\tau}{m}
 =\frac{\mu(Q)^\tau}{L}.
\end{align*}
Fix a color $h$ and one of its labels in $F$. By \cref{lem:signs} the
remaining $d$ colors have a sign cover of bounded cost at exponent
$\tau>1-1/d$. Restoring the fixed label multiplies that cost by
$n_h^{-\tau}$. Summing over the $n_h$ choices of the label gives
\begin{align*}
 1=\lambda(\V)\lesssim_q\frac{n_h\cdot n_h^{-\tau}}L=\frac{n_h^{1/q}}L .
\end{align*}
The argument uses of $M$ only that it bounds the weight of every good
box, so it applies on $Q$ as well.
\end{proof}

\subsection{Factoring the projected volumes}

We write proper determinants, up to bounded factors, as products of
functions of single labels.

\begin{lemma}[Proper determinants]\label{lem:factor}
Fix a list of $l$ proper determinants of the input columns,
each nonzero on all transversals. There is a cover by boxes $Q$ with
\begin{align*}
 \sum_Q \mu(Q)^\sigma\lesssim_{q,l,\sigma}1
\end{align*}
such that on each box the following hold.
\begin{itemize}[nosep]
\item[(i)] The determinants have constant strict signs, also on a product of
bounded-vertex polytopes enclosing the respective sides.
\item[(ii)] On each entire box, the absolute value of each determinant is within
a bounded factor of a positive constant times a product of positive
functions, one per variable color of that determinant.
\end{itemize}
The vertex counts and comparison factors are bounded in terms of
$q,l$ alone.
\end{lemma}

\begin{proof}
Every proper determinant uses $s\le d$ colors, and $\sigma>1-1/d\ge1-1/s$. By
\cref{lem:signs} we may fix the signs of boundedly many of them, leaving
unused colors unrestricted. We do this repeatedly. The tests of each round may
depend on the box found so far, and by \eqref{eq:costrule} the costs multiply.

\emph{Constant signs.}
Fix the signs of the given determinants and apply \cref{lem:enclose}. This
gives (i).

\emph{The largest term.}
Take one of the determinants, $G$, and expand it in fixed convex
representations. By (i) its nonzero vertex terms all have the same sign. If
$T_*$ is one of largest magnitude and $N=O_{q,l}(1)$ is the number of terms,
\begin{align*}
 |T_*|\le|G|\le N|T_*| .
\end{align*}
The magnitude of $T_*$ is a constant times one coefficient per color. Hence
(ii) holds on every box on which the same index gives the largest term
throughout.

\emph{Fixing the index.}
Split each side into at most $2^v$ parts according to which coefficients
vanish. By concavity of $t^\sigma$ this multiplies the cost by a bounded
factor. On each part a given term is either zero everywhere or nonzero
everywhere. For two nonzero terms $T,T'$ in $s$ colors we have
\begin{align*}
 \log\frac{|T|}{|T'|}=\sum_{j=1}^su_j(X_j)-a_0
\end{align*}
for some functions $u_j$ and a constant $a_0$. We test whether
$\sum_ju_j(X_j)>a_0$. Replace $a_0$ by a slightly larger number $a$ that is not a
value of the sum. This does not change the answers, since there are finitely
many tuples. With $w_j\coloneqq u_j(X_j)-(a+1)/s$, multilinearity gives
\begin{align*}
 \det(e_1+w_1\ind,\ldots,e_s+w_s\ind)
 =1+\sum_j w_j
 =\sum_j u_j(X_j)-a ,
\end{align*}
because terms with two copies of $\ind$ vanish. The test is thus the sign of an
$s$-color determinant that is nonzero on every transversal. By
\cref{lem:signs} we may fix all pairwise comparisons, and with them the index
of the largest term.
\end{proof}

Choose $v$ as in \cref{sec:dual} and use volume units in which
$D_s=|g_s|$. Apply \cref{lem:factor} to the $q$ proper determinants
$g_s$. Since $\mu(Q)^\tau\le\mu(Q)^\sigma$, some box in the cover
has $L_Q\gtrsim_q L$. On this entire box, including tuples of
weight zero, there are constants $c_s>0$ and positive functions
$f_h^s$ of individual labels such that
\begin{align}\label{eq:unary}
 B^{-1}\le\frac{D_s(X)}{c_s\prod_{h\ne s} f_h^s(X_h)}
 \le B\qquad(s\in[q]),
\end{align}
with $B$ bounded in terms of $q$. It suffices to bound the ratio
on this box. From now on all $g_s$ have constant strict signs,
a property inherited by every subbox.

\subsection{Induction on the number of distinct functions}

Normalize the functions of each color $h$ to equal one at a
common reference label of that color, absorbing constants into $c_s$.
Count
\begin{align*}
 r\coloneqq\sum_{h=1}^q \bigl(\big|\{f_h^s:s\ne h\}\big|-1\bigr)\le q(q-2).
\end{align*}
Restriction and renormalization cannot increase $r$ or $B$.
We bound $L$ by $C_r(B)$ for products with fixed signs of the
$g_s$, satisfying \eqref{eq:unary} with count at most $r$.
For $r=0$, each color $h$ has just one function $f_h$. Divide its
labels by $f_h$. This gives \eqref{eq:stable} with $K=B$, so
\cref{prop:stable} applies.

For $r>0$ maximize $L$ on a subbox and normalize again. This gives
\eqref{eq:boxlaw}. If the count drops, use induction.
Otherwise let $\operatorname{spr}(f)\coloneqq\max f/\min f$.
If two distinct functions of one color satisfy
\begin{align*}
 \operatorname{spr}(f_h^i/f_h^j)\le 3B^6,
\end{align*}
replace all occurrences of the first by the second. Since their ratio
equals one at the reference label, it lies in $[(3B^6)^{-1},3B^6]$
everywhere, reducing the count with new error at most $3B^7$. Induction gives $L\le C_{r-1}(3B^7)$.
It therefore suffices to find such a pair after a restriction
retaining a constant fraction of $L$.

\subsection{Choosing two colors}

Assume from now on that the count is positive and every two distinct
functions in one color have ratio of spread greater than $3B^6$.
Say that $h$ \emph{separates} $i,j$ if $h\notin\{i,j\}$ and
$f_h^i\ne f_h^j$.

\begin{lemma}\label{lem:pair}
There are distinct colors $i,j,k$ such that $k$ separates $i,j$
and no other color separates $i,j$.
\end{lemma}

\begin{proof}
We first show that among three colors at most one separates the
other two. Suppose both $h$ and $i$ do so in the triple $h,i,j$.
Fix the projected columns outside the triple and quotient by their
span, which multiplies $d$-dimensional determinants by a common factor.
In the resulting plane fix the column of color $j$ and make
it $(0,1)$. The other two columns have nonzero first coordinates
by nonvanishing of $D_h,D_i$. Write them as $x(1,t_h)$ and
$y(1,t_i)$. For a common $K>0$ the planar determinants give
\begin{align*}
 D_h=K|y|,\qquad D_i=K|x|,\qquad D_j=K|xy(t_h-t_i)|.
\end{align*}
By \eqref{eq:unary}, the distance $|t_h-t_i|=K D_j/(D_hD_i)$
is within a factor $B^3$ of
\begin{align*}
 c a(X_h)b(X_i),\qquad
 a=\frac{f_h^j}{f_h^i},\qquad b=\frac{f_i^j}{f_i^h},
\end{align*}
where $c>0$ is independent of $X_h,X_i$.

Let $a_-,a_+$ be the minimum and maximum of $a$, attained at labels with
slopes $t_h^-,t_h^+$. Define $b_-,b_+$ and $t_i^-,t_i^+$ in the same way for
$b$. The triangle inequality gives
\begin{align*}
 |t_h^+-t_i^+|
 \le |t_h^+-t_i^-|+|t_i^--t_h^-|+|t_h^--t_i^+| .
\end{align*}
The comparison above holds for all four pairs of labels, since
\eqref{eq:unary} holds on the entire box. The left side is at least
$B^{-3}ca_+b_+$, and the terms on the right are at most $B^3c$ times
$a_+b_-$, $a_-b_-$ and $a_-b_+$. Dividing by $B^{-3}ca_+b_+$ we get
\begin{align*}
 1\le B^6\Big(\frac{b_-}{b_+}+\frac{a_-b_-}{a_+b_+}+\frac{a_-}{a_+}\Big).
\end{align*}
Both $a_+/a_-$ and $b_+/b_-$ are spreads of ratios of distinct functions and
exceed $3B^6$. The right side is therefore below one, a contradiction.

For a pair $i,j$ let $S(i,j)$ be its set of separators. Write
$i\sim_h j$ if $f_h^i=f_h^j$, an equivalence relation on the colors
other than $h$. Since $r>0$, some $S(i,j)$ is nonempty. Choose a
smallest nonempty $S(i,j)$ and
$k\in S(i,j)$. We claim that
\begin{align}\label{eq:separators}
 S(i,k)\cup S(j,k)\subseteq S(i,j)\setminus\{k\}.
\end{align}
The color $k$ is not in the left side by definition. Since $k$ separates
$i,j$, the three-color property for $i,j,k$ shows that $i\notin S(j,k)$ and
$j\notin S(i,k)$.

Now let $h$ be a fourth color outside $S(i,j)$, so $i\sim_hj$. Suppose that
$h$ separates $k$ from $i$ or from $j$. Then it separates $k$ from both. The
three-color property for $h,k,i$ and for $h,k,j$ shows that $k$ does not
separate $h$ from $i$ or $j$, and hence
\begin{align*}
 i\sim_kh\sim_kj .
\end{align*}
This contradicts $k\in S(i,j)$ and proves \eqref{eq:separators}.

By minimality the two sets on the left of \eqref{eq:separators} are empty. If
some $h\ne k$ separated $i,j$, then $f_h^k$ would differ from $f_h^i$ or
$f_h^j$, and $h$ would belong to one of them. Thus $S(i,j)=\{k\}$.
\end{proof}

Fix $i,j,k$ as in the lemma and put
\begin{align*}
 \theta(X_k)\coloneqq \frac{c_j}{c_i}
                     \frac{f_k^j(X_k)}{f_k^i(X_k)} .
\end{align*}
The functions of all colors outside $i,j,k$ cancel in the quotient
of the products for $D_j$ and $D_i$. Our remaining task is to find,
when $L$ is large, a box keeping a constant fraction of $L$ on which
$\theta$ varies by at most a factor two. This will allow the merge
in color $k$. We first prove two probability estimates and then
find the box in \cref{sec:gap}.

\section{Comparing two intersections}\label{sec:cofactors}

The point $p_i$ ignores column $X_i$. We can therefore remove a
particular column from an evaluation by moving to the intersection
that omits it. The next estimate controls the relative error. We
will also use it to put all the intersections in the same cell.

\pagebreak[3]
\begin{lemma}[Agreement]\label{lem:agree}
For $a\ne b$, every fixed $U\in\R^q$ and $\eta>0$,
\begin{align}\label{eq:agreement}
 \lambda\left\{|p_a(U)-p_b(U)|>
       \eta\big(|p_a(U)|+|p_b(U)|\big)\right\}
 \lesssim_{q,\eta} 1/L .
\end{align}
\end{lemma}

The vector $U$ must be fixed before drawing the tuple. For example,
taking $U=X_a$ would give $p_b(U)=0$ and $p_a(U)\ne0$ everywhere.

\begin{proof}
Write $\phi_s\coloneqq \phi_s(U)$ and $G\coloneqq\det X[a\leftarrow U,b\leftarrow v]$.
We first show the identity
\begin{align}\label{eq:cofactor}
 F G=\phi_a g_b-\phi_b g_a .
\end{align}
Consider the $2\times2$ minor of $X^{-1}(U,v)$ in rows $a,b$. By Cramer's rule
its entries are $\phi_a/F,g_a/F$ and $\phi_b/F,g_b/F$. It also equals the
determinant of the identity matrix with columns $a,b$ replaced by $X^{-1}U$ and
$X^{-1}v$, which is $G/F$. Multiplying by $F^2$ gives \eqref{eq:cofactor}.

Let $E$ be the event in \eqref{eq:agreement}. By \eqref{eq:evaluation}, after
multiplication by $|g_ag_b|>0$ its defining inequality reads
\begin{align*}
 |\phi_ag_b-\phi_bg_a|>\eta\big(|\phi_ag_b|+|\phi_bg_a|\big).
\end{align*}
With \eqref{eq:cofactor} this becomes
\begin{align}\label{eq:disagree}
 |\phi_a g_b|+|\phi_b g_a|<\frac{|F G|}\eta .
\end{align}
We will deduce that no vertex term of $F$ is much larger than $F$.

A small perturbation of $U$ keeps every strict disagreement and makes
$\phi_a,\phi_b,G$ nonzero on all tuples. Only finitely many hyperplanes of
choices are excluded, by independence and genericity of $v$. Apply
\cref{lem:factor} to the five proper determinants
\begin{align*}
 \phi_a,\quad\phi_b,\quad g_a,\quad g_b,\quad G .
\end{align*}
On each box $Q$ of the resulting cover, all vertex terms of each of them have
one sign.

Fix $X\in E\cap Q$ and a vertex term of $F$. Write this term as $\det Z$, with
each coefficient included in its column $Z_j$. For $S\subseteq[q]$ let $X^S$
arise from $X$ by adding $Z_j$ to $X_j$ for all $j\in S$. This doubles one
coefficient in each selected column. In the five determinants every vertex
term keeps its sign and grows by a factor between $1$ and $2^q$, and so do the
determinants themselves. In particular $|G(X^S)|\ge|G(X)|$. By
\eqref{eq:cofactor} at $X^S$ and \eqref{eq:disagree} at $X$,
\begin{align*}
 |F(X^S)|\le 4^q\frac{|\phi_a g_b|+|\phi_b g_a|}{|G|}
 <\frac{4^q}\eta|F(X)| ,
\end{align*}
where the middle expression is evaluated at $X$. We recover $\det Z$ from
these values. In the alternating sum over $S$, multilinearity cancels every
term that omits some $Z_j$, and
\begin{align*}
 |\det Z|=\Big|\sum_{S\subseteq[q]}(-1)^{q-|S|}F(X^S)\Big|
 \le \frac{8^q}\eta |F(X)| .
\end{align*}

This satisfies the bounded-cancellation hypothesis of \cref{lem:local}
on $E\cap Q$ without requiring a fixed sign on $F$. Since $\tau>\sigma$,
summing over the cover gives
\begin{align*}
 \lambda(E)\le\sum_Q\frac{m(E\cap Q)}m
 \lesssim_{q,\eta}\frac1L\sum_Q\mu(Q)^\tau\lesssim_{q,\eta}\frac1L .
\end{align*}
\end{proof}

\section{Tests chosen by one label}\label{sec:transfer}

We will need to transfer a small probability from independent
labels to targets. The test may depend on one of the labels that
define the intersection. Fixing that label leaves a simple way
to count intersections by their ranks in the remaining colors.

\begin{lemma}[Transfer]\label{lem:transfer}
Fix $a\ne k$. Assume \eqref{eq:boxlaw} and that $g_a$ has constant
strict sign on the product. For each $X_k$ specify a Boolean
combination of at most $T$ affine halfspace tests on $H_k$, allowing
ties. Let $E$ be the event that $p_a$ passes.
For $\alpha=\tau-\sigma$ and all sufficiently small $h>0$ with
$\max_j 1/n_j\le h^2$,
\begin{align}\label{eq:transfer}
 \lambda(E)\lesssim_q \log^d(1/h)
 \left((\mu(E)+Th)^\alpha+h^{-d}/L\right).
\end{align}
\end{lemma}

\begin{proof}
Apply \cref{lem:refine} in dimension $d$ with mass $1/n_j$ per
label of color $j$, starting with a simplex containing all intersections
in its interior. This gives a family $\mathcal C$ of cells. Assign each
intersection to one cell containing it. To make the choice unique, test
membership after translating all points by the same tiny generic vector. By
finiteness each original point still lies in its assigned closed cell.

In each cell list all labels $X_k$ for which some point of the cell on $H_k$
passes. Let $E'$ be the event that $X_k$ is listed in the cell of $p_a$. Then
\begin{align*}
 E\subseteq E' .
\end{align*}
We bound $\mu(E')$ first and then deduce a bound on $\lambda(E')$.

\emph{Ranks of the intersections.}
Under $\mu$ fix $X_k$. Besides color $k$, there are $s=d-1$ colors defining
$p_a$. In each of them, independently extend the drawn label to a uniform set
of
\begin{align*}
 r\coloneqq\Big\lfloor\frac1{4h}\Big\rfloor
\end{align*}
distinct labels containing it. For $p\in H_k$ record the $s$ counts of labels
$Z$ in the respective sets with $p(Z)<0$ (\cref{fig:ranks}).

Conditional on the sets, the original labels are independent and
uniform in them. Their $r^s$ transversals give distinct points by
general position. We show that they even give distinct count vectors.

Let $p\ne p'$ be two of these points. We claim that the linear functional
$p'-p$ has one strict sign on all labels of some color. Otherwise, in
the set of each of the $s$ colors some convex combination $\bar Z_j$ of the
labels satisfies
\begin{align*}
 (p'-p)(\bar Z_j)=0 .
\end{align*}
The functional also vanishes on $X_k$ and on $v$, since $p,p'\in H_k$ and
$p(v)=p'(v)=-1$. But $X_k$, $v$ and the $s$ vectors $\bar Z_j$ form a
basis of $\R^q$. Indeed, their determinant is by multilinearity a convex
combination of values of $g_a$, all of one strict sign. This forces
$p=p'$, a contradiction.

Take a color where $p'-p$ is, say, positive on all labels. Going from $p$
to $p'$ then makes no new evaluation negative. The label defining $p'$ in
this color is negative at $p$ and zero at $p'$, so the count
strictly decreases. The two count vectors therefore differ. Each count is
at most $r-1$, because one label of each color vanishes at the point.
Hence the $r^s$ count vectors fill $\{0,\ldots,r-1\}^s$, and the count
vector of $p_a$ is uniform on this grid.

\begin{figure}[ht]
 \centering
 \begin{tikzpicture}[font=\small,ink,line cap=round,line join=round]
 \begin{scope}[x=1.36cm,y=1.05cm]
  \clip (-.65,-.42) rectangle (3.95,2.9);
  \foreach \a/\b in {0/.12,1.6/-.11,3/.1}{
   \draw[thick,sea] ({\a-.5*\b},-.5)--({\a+3*\b},3);
  }
  \foreach \c/\d in {0/.12,1.3/-.05,2.2/.07}{
   \draw[thick,rust] (-.7,{\c-.7*\d})--(4,{\c+4*\d});
  }
  \draw[ink,densely dashed,thick] (-.65,.273)--(3.95,2.021);
  \foreach \a/\b in {0/.12,1.6/-.11,3/.1}{
   \foreach \c/\d in {0/.12,1.3/-.05,2.2/.07}{
    \fill[ink] ({(\a+\b*\c)/(1-\b*\d)},{(\c+\d*\a)/(1-\b*\d)}) circle (2.2pt);
   }
  }
  \node[above] at (3.66,1.91) {$D$};
 \end{scope}
 \begin{scope}[shift={(7.20,0)},x=1cm,y=.85cm]
  \draw[ink!26] (0,0) grid[xstep=1cm,ystep=.85cm] (3,3);
  \foreach \i in {0,1,2,3}{
   \node[below=2pt,sea] at (\i,0) {$\i$};
   \node[left=2pt,rust] at (0,\i) {$\i$};
  }
  \draw[ink,dashed,thick] (0,1)--(2,1)--(2,2)--(3,2);
  \foreach \x/\y in {0/1,1/1,2/1,2/2,3/2}{
   \draw[thick,sea,fill=mist] (\x,\y) circle (4.2pt);
  }
  \foreach \x in {0,1,2}{
   \foreach \y in {0,1,2}{\fill[ink] (\x,\y) circle (2.2pt);}
  }
 \end{scope}
\end{tikzpicture}
 \caption{Count the steep (teal) lines strictly to the left and the
 shallow (rust) lines strictly below. The nine intersections give the
 nine black dots in the rank grid. The displayed segment of $D$ visits
 only the five circled ranks.}
 \label{fig:ranks}
\end{figure}
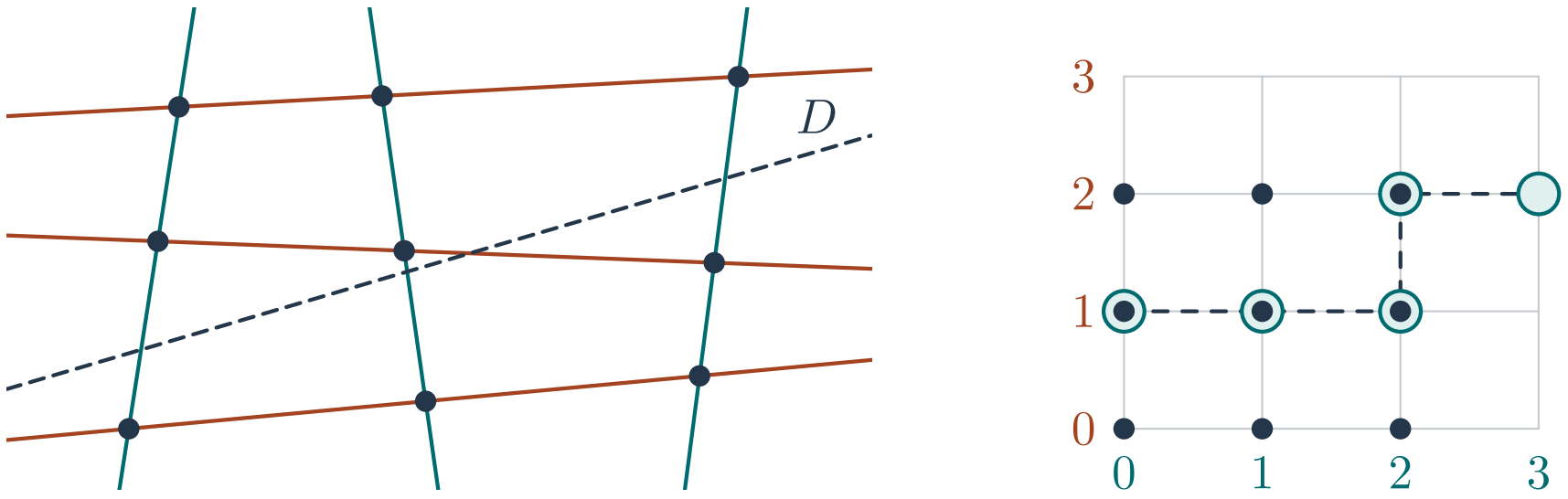

\emph{The boundary of a test.}
Fix one nonconstant test on the $(d-1)$-dimensional hyperplane $H_k$, with
boundary $D\subset H_k$, and let $M_D$ be the event that the cell of $p_a$
meets $D$. Only $O_q(r^{s-1})$ count vectors occur as $p$ ranges over $D$. Indeed,
adding one hyperplane at a time in dimension $u$ splits each convex face
of constant signs in $\{-,0,+\}$ that it cuts into two sides and an
intersection face on that $(u-1)$-dimensional hyperplane. By induction,
$sr$ hyperplanes partition the $(s-1)$-dimensional flat $D$ into at most
$\sum_{i=0}^{s-1}2^i\binom{sr}{i}=O_q(r^{s-1})$ sign faces, and each
sign face determines one count vector.

Now condition instead on the original tuple, fixing the cell $\Delta$
assigned to $p_a$. Let $A_\Delta$ be the event that all $s(r-1)$ additional
hyperplanes miss the closed cell $\Delta$. A given additional label of
color $j$ is uniform among $n_j-1$ labels, and $1/(n_j-1)\le2/n_j$. The
conflict mass $b_\Delta\le h$ sums $1/n_j$ over the conflicting labels of all
colors, so a union bound gives
\begin{align*}
 \Pr(A_\Delta\mid X)\ge1-2rb_\Delta\ge1-2rh\ge\tfrac12 .
\end{align*}

When $M_D\cap A_\Delta$ occurs, the additional hyperplanes keep constant
strict signs throughout $\Delta$. Among the hyperplanes of the $s$ sets,
only those defining $p_a$ meet $\Delta$. Thus the count vector at $p_a$ differs by at
most $1$ per color from a count vector on $\Delta\cap D$, giving at most
$3^s$ possibilities per vector on $D$. The uniform distribution on the
grid now shows
\begin{align*}
 \mu(M_D)\le2\Pr(M_D\cap A_\Delta)\lesssim_q\frac{r^{s-1}}{r^s}
 \lesssim_q h .
\end{align*}

\emph{The cost of accepting a whole cell.}
If $E'$ occurs without $E$, some test has different answers at two points
of the convex slice $\Delta\cap H_k$, so its boundary meets the slice.
Summing over the $T$ boundaries and averaging over $X_k$ gives
\begin{align*}
 \mu(E')\le\mu(E)+O_q(Th) .
\end{align*}

\emph{All intersections in one cell.}
Using $p(v)=-1$, write each shifted facet test of a cell in the
homogeneous form $p(U)>0$ or $p(U)<0$. If $p_b(U)$ and $p_c(U)$ have
opposite signs, then
\begin{align*}
 |p_b(U)-p_c(U)|=|p_b(U)|+|p_c(U)| .
\end{align*}
By \cref{lem:agree} with $\eta=1/2$ this has target probability $O_q(1/L)$.
There are $O_q(|\mathcal C|)$ facets in all. Hence all $p_j$ are assigned to
the same cell $\Delta$ except on target mass $O_q(|\mathcal C|/L)$. On this
agreement event even the omitted hyperplane $H_a$ meets $\Delta$, since
$H_a$ contains $p_j$ for $j\ne a$.

\emph{Charging the listed labels.}
For each cell $\Delta\in\mathcal C$, let $u_\Delta$ be the
$\mu$-probability that $E'$ holds and $p_a$ is assigned to $\Delta$. Then
\begin{align*}
 \sum_{\Delta\in\mathcal C}u_\Delta=\mu(E') .
\end{align*}
In the $d$ colors defining $p_a$, restrict to the labels meeting $\Delta$,
keeping only the listed labels in color $k$. Each of these $d$ lists has mass
at most $h$. By \cref{lem:signs} we may cover their product by boxes on which
the facet signs of $\Delta$ in \eqref{eq:evaluation} are fixed. We keep only
the $d$-color boxes $Q$ assigning $p_a$ to $\Delta$. Under the
$d$-color marginal $\mu_{\ne a}$ they satisfy
\begin{align*}
 \mu_{\ne a}(Q)\le u_\Delta,\qquad
 \sum_Q\mu_{\ne a}(Q)^\sigma\lesssim_q h^{d\sigma} .
\end{align*}
The first bound holds because every tuple in $Q$ has a listed label $X_k$
and assigns $p_a$ to $\Delta$. The second is the bound of \cref{lem:signs}
multiplied by the cost of the $d$ lists.

On agreement, $X_a$ belongs to the conflict list of $\Delta$ in color $a$,
which has mass at most $h$. We extend each $Q$ by this list and apply
\eqref{eq:boxlaw}. The target mass charged to $\Delta$ is at most
\begin{align*}
 \sum_Q(h\mu_{\ne a}(Q))^\tau
 &\le h^\tau u_\Delta^\alpha\sum_Q\mu_{\ne a}(Q)^\sigma\\
 &\lesssim_q h^{\tau+d\sigma}u_\Delta^\alpha
 =(h^d)^{1-\alpha}u_\Delta^\alpha .
\end{align*}
The last step uses $\tau+d\sigma=d(1-\alpha)$. Summing over
$\Delta\in\mathcal C$ by H\"older's inequality gives
\begin{align}\label{eq:common}
 \lambda(E')\lesssim_q
 (|\mathcal C|h^d)^{1-\alpha}\mu(E')^\alpha+|\mathcal C|/L .
\end{align}
Substituting \eqref{eq:count} and our bound on $\mu(E')$ into
\eqref{eq:common} gives \eqref{eq:transfer}.
\end{proof}

\section{Comparing two anchors and merging the factors}\label{sec:gap}

Return to the colors $i,j,k$ and the scale $\theta(X_k)$ from
\cref{sec:extremal}. We seek a box on which $\theta$ varies by at
most a factor two. We first compare it with a quantity that omits
$X_k$, namely a ratio of evaluations at $p_k$. The comparison comes
from sampling on a line through $p_i,p_j$.

\subsection{Two fixed anchors}

For labels $X'_i$ and $X'_j$ we use the anchors
\begin{align*}
 U\coloneqq\frac{X'_i}{f_i^j(X'_i)},\qquad V\coloneqq\frac{X'_j}{f_j^i(X'_j)}.
\end{align*}
Each vector depends only on the label used to make it.

\pagebreak[3]
\begin{lemma}\label{lem:comparison}
If $L$ is sufficiently large in terms of $q,B$, there are two
fixed anchors $U,V$ such that for $C=20B^2$,
\begin{align}\label{eq:compare}
 \lambda\left\{0<\frac{\theta(X_k)}{4C}|p_k(V)|
 \le |p_k(U)|\le 4C\theta(X_k)|p_k(V)|\right\}\gtrsim_q 1 .
\end{align}
\end{lemma}

\begin{proof}
\emph{Distances on a line.}
The $d-1$ columns $Y$ outside $i,j$, including $X_k$, determine
the line $\ell$ through $p_i,p_j$. Its direction annihilates $Y,v$, so it is proportional
to $Z\mapsto\det(Y,Z,v)$. On $\ell$ the evaluations at $U,V$ have
distinct zeros $t_U,t_V$ by general position. Their nonzero slopes
have absolute ratio
\begin{align*}
 \frac{|\det(Y,U,v)|}{|\det(Y,V,v)|}
 =\frac{D_j(X')}{D_i(X')}\frac{f_j^i(X'_j)}{f_i^j(X'_i)},
\end{align*}
where $X'$ uses the anchor labels $X'_i,X'_j$.
In \eqref{eq:unary} the two anchor factors cancel by definition of
$U,V$, and all factors from $Y$ except those of $X_k$ cancel by
\cref{lem:pair}. Thus the slope ratio is within a factor $B^2$ of
$\theta=\theta(X_k)$.
For the scores $a_U(p)=|p(U)|$ and $b_V(p)=\theta|p(V)|$, this gives
\begin{align}\label{eq:slopes}
 B^{-2}\frac{|p-t_U|}{|p-t_V|}
 \le\frac{a_U(p)}{b_V(p)}
 \le B^2\frac{|p-t_U|}{|p-t_V|}
 \qquad(p\in\ell,\ p\ne t_V).
\end{align}

\emph{A test on $H_k$.}
Fix an integer $J\ge1$, sufficiently large in terms of $q$ alone, to be
specified below. Draw $J$ anchors of each color independently and uniformly
with replacement from their label sets. We say that a point $p\in H_k$ is
\emph{clear} if all its scores are positive and
\begin{align*}
 \frac{a_U(p)}{b_V(p)}\notin\Big[\frac1C,C\Big]
 \qquad\text{for all sampled }U,V .
\end{align*}
In this case we mark $p$ by the color of its smallest score. The two colors
cannot tie. A point that is not clear receives no mark. Let $E_i$ be the event
that $p_i$ receives mark $i$, and $E_j$ the event that $p_j$ receives mark $j$.

For fixed anchors, each event is a Boolean combination of $O(J^2)$ affine tests
on $H_k$. Indeed, once the signs of $p(U)$ and $p(V)$ are known, comparing
$a_U(p)$ with a multiple of $b_V(p)$ is an affine condition on $p$, and only
$X_k$ enters its coefficients.

\emph{Only one zero can pass.}
Under $\mu$ fix $Y$ and the anchors of color $i$. The point $p_i$ is the zero
on $\ell$ of the label $X_j$. This label and the $J$ sampled labels of color
$j$ are $J+1$ exchangeable draws. We let each of them play the role of $X_j$,
with the others as anchors, and claim that $E_i$ occurs for at most one choice.

Suppose that it occurs for a draw with zero $x$. Let $U$ minimize $a_U(x)$, so
that $a_U(x)/b_V(x)<1/C$ for all $V$. Consider any other draw, with zero $y$.
It is an anchor at $x$ and has a positive score there, so $y\ne x$. Applying
\eqref{eq:slopes} with $t_V=y$ gives
\begin{align*}
 |x-t_U|<\frac{B^2}C|x-y|<\frac{|x-y|}{10}.
\end{align*}
Now let the second draw play the role of $X_j$. Then the first one is an
anchor $V_x$ with zero $x$. The last bound and \eqref{eq:slopes} with
$t_V=x$ give (\cref{fig:gap})
\begin{align*}
 0.9<\frac{|y-t_U|}{|y-x|}<1.1,\qquad
 \frac1C\le\frac{a_U(y)}{b_{V_x}(y)}\le C .
\end{align*}
So $y$ is not clear, and $E_i$ does not occur for the second draw. This proves
the claim.

By exchangeability the expected value of $\mu(E_i)$ over the anchors is at most
$1/(J+1)$. The same holds for $\mu(E_j)$ by symmetry. Fix anchors with
\begin{align}\label{eq:few}
 \mu(E_i)+\mu(E_j)\le \frac2{J+1}.
\end{align}

\emph{Comparing the scores at $p_k$.}
Recall from \cref{sec:extremal} that \eqref{eq:boxlaw} holds and the
strict signs of $g_i,g_j$ persist under restriction. By \cref{lem:mass}
the largest label mass $w\coloneqq\max_h 1/n_h$ of the current box satisfies
$w\lesssim_q L^{-q}$. Take $h=J^{-3}$ and
$L\ge J^{3d+1}$, so $w\le h^2$ for large $J$. Since $T=O(J^2)$, applying
\cref{lem:transfer} to $E_i$ and $E_j$ and using \eqref{eq:few} gives
\begin{align*}
 \lambda(E_i\cup E_j)\lesssim_q
 (\log J)^d\big(J^{-\alpha}+J^{-1}\big)\le 1/4
\end{align*}
for our fixed sufficiently large $J=J(q)$.

Apply \cref{lem:agree} with $\eta=1/3$ to each anchor $W$ and
each $a\in\{i,j\}$. Except on target mass $O_q(J/L)$,
\begin{align*}
 \tfrac12|p_k(W)|\le |p_a(W)|\le 2|p_k(W)|
 \qquad\text{for all these choices}.
\end{align*}
We may take $L$ large enough in terms of $q$ that this exceptional mass
is at most $1/4$.

All anchor evaluations are then nonzero at $p_i,p_j,p_k$. Indeed, $p_i$
omits $H_i$, and any $q$ labels are independent even within color $i$. So
$p_i(U)\ne0$ for every anchor $U$, also when $X'_i=X_i$. Likewise
$p_j(V)\ne0$. Agreement carries this over to the other two points.

Consider a target outside $E_i\cup E_j$ for which agreement holds. These
targets have mass at least $1/2$. We claim that some sampled pair satisfies
the comparison in \eqref{eq:compare}. Otherwise each ratio
$a_U(p_k)/b_V(p_k)$ is below $1/(4C)$ or above $4C$. Agreement changes a ratio by
at most a factor four, so for every pair $U,V$
\begin{align*}
 \text{either}\quad
 \frac{a_U(p_i)}{b_V(p_i)},\frac{a_U(p_j)}{b_V(p_j)}<\frac1C
 \qquad\text{or}\qquad
 \frac{a_U(p_i)}{b_V(p_i)},\frac{a_U(p_j)}{b_V(p_j)}>C .
\end{align*}
Thus $p_i$ and $p_j$ are both clear. We show that they receive the same mark.

Suppose that $p_i$ has mark $i$, with smallest score at an anchor $U_*$. The
first alternative then holds for $U_*$ and every $V$. At $p_j$ the score of
$U_*$ is therefore smaller than all scores of color $j$, and $p_j$ also has
mark $i$. By symmetry, if $p_i$ has mark $j$, then so does $p_j$. In the first
case $E_i$ occurs, and in the second $E_j$ occurs. Both were excluded, which
proves the claim.

So on target mass at least $1/2$ some sampled pair satisfies
\eqref{eq:compare}. There are $J^2$ pairs, and one fixed pair does so on
mass at least $1/(2J^2)$, as required.
\end{proof}

\subsection{A box on which the ratio varies little}

The ratio of evaluations at $p_k$ in \eqref{eq:compare} does not involve
$X_k$. Factoring it isolates $\theta$ and yields the box for the merge.

\begin{lemma}\label{lem:freeze}
Under the hypotheses of \cref{lem:comparison} there is a box $Q$
with $L_Q\gtrsim_{q,B} L$ on which $\theta$ has spread at most two.
\end{lemma}

\begin{proof}
Fix $U,V$ as in \cref{lem:comparison}. By \eqref{eq:evaluation},
\begin{align*}
 \frac{|p_k(U)|}{|p_k(V)|}
 =\frac{|\phi_k(U)|}{|\phi_k(V)|}
\end{align*}
where defined. Neither determinant uses $X_k$.
Delete the anchor labels from colors $i,j$. A repeated column
would force one determinant to vanish, so this preserves the
event in \eqref{eq:compare}. Both determinants are now nonzero on every
remaining tuple by general position, including within colors $i$ and $j$.

Apply \cref{lem:factor} to the two determinants. On each resulting
box $P$, their ratio factors up to a bounded error. Thus on
the event in $P$, for some positive one-label functions with
$u_k=\theta$ and $K$ depending only on $q,B$,
\begin{align}\label{eq:freeze}
 K^{-1}\le\prod_{h=1}^q u_h(X_h)\le K.
\end{align}
Here the factors other than $\theta$ represent the reciprocal ratio. The
boxes satisfy $\sum_P\mu(P)^\tau\lesssim_q1$, since $\mu(P)$ under the
full marginals is at most its probability after deleting the two anchor
labels.

Group the labels in each side of $P$ by the integer $t_h$ such that
$2^{t_h}\le u_h(X_h)<2^{t_h+1}$. Let $\nu_h(t_h)$ be the fraction
of that side in the group, and $Q_t$ the product of the groups.
Every $Q_t$ has $\theta$ of spread at most two, and only
$O_{q,B}(1)$ values of $\sum_h t_h$ occur in \eqref{eq:freeze}.

For each such value $a$, any $q-1$ indices determine the last.
Since $\tau=(q-1)/q$, the arithmetic--geometric mean inequality gives
\begin{align}\label{eq:holder}
 \sum_{\sum_h t_h=a}\left(\frac{\mu(Q_t)}{\mu(P)}\right)^\tau
 &\le\frac1q\sum_{\ell=1}^q
      \sum_{\sum_h t_h=a}\prod_{h\ne\ell}\nu_h(t_h)=1 .
\end{align}
Indeed, the geometric mean of the $q$ products at each $t$ is
$(\prod_h\nu_h(t_h))^\tau$, and each inner sum on the right equals
one when we allow empty groups. Multiplying by $\mu(P)^\tau$ and
summing over $a$ and $P$ gives a cover of the event of total cost
$O_{q,B}(1)$. Its target probability is bounded below by
\eqref{eq:compare}, so the restriction estimate in
\cref{sec:extremal} gives the desired box.
\end{proof}

\begin{proof}[Completion of the proof of \cref{thm:product}]
In the induction of \cref{sec:extremal} it remains to handle the
pair from \cref{lem:pair}. If $L$ is below the threshold of
\cref{lem:comparison}, it is already bounded in terms of $q,B$.
Otherwise pass to the box from \cref{lem:freeze}. The ratio
$f_k^j/f_k^i$ has the same spread as $\theta$, hence at most two.
After normalization the two functions either coincide or can be
merged. In both cases the count drops and the comparison factor
is at most $3B^7$. Induction yields
\begin{align*}
 L\lesssim_{q,B} L_Q\le C_{r-1}(3B^7).
\end{align*}
This proves the required bound $C_r(B)$ for every $r$.
The original factorization has $r\le q(q-2)$ and $B$ bounded in
terms of $q$ alone, and retained a constant fraction of the original
ratio. Thus $L\lesssim_q 1$ on the initial product, as claimed.
\end{proof}

\section{Further comparisons}\label{sec:more}

We describe where the earlier arguments lose, give details of the interval
argument behind the planar bound, and then compare the hypotheses of several related
selection theorems.

\subsection{Earlier bounds}

Alon et al.~\cite[Section~6]{ABFK92} count
products of $q$ classes of $t$ points each, requiring all $t^q$ choices
of one point per class to be chosen tuples. Erd\H{o}s--Simonovits
supersaturation, which holds for arbitrary hypergraphs, gives the factor
$\eps^{t^q}$ in this count. The colored Tverberg theorem of
\v Zivaljevi\'c and Vre\'cica~\cite{ZV92} supplies a $t$ large enough to
find $q$ disjoint choices with a common point in their convex hulls.
Thus the exponent is $t^{d+1}$, and Blagojevi\'c et al.\ improved it by
lowering $t$ from $4d+1$ to $2d+2$ (see Rubin~\cite[p.~2]{Rubin24}).

In Rubin's partition into $r$ parts
\cite[Corollary~3.3, Theorem~3.4 and Sections~3.5, 5.3]{Rubin24}, a
subset of $q$ points is exceptional if it repeats a part or the
simplices spanning its $q$ parts lack a common interior point.
The exceptional fraction is $O_d(r^{-1/(d^4+d)})$. If $r$ is a large
multiple of $\eps^{-(d^4+d)}$, this is smaller than $\eps/2$, and the
remaining simplices fall into at most $\binom rq$ groups. The initial
exponent is therefore
\begin{align*}
 (d^4+d)q+1 .
\end{align*}
To reach $(d^4+d)q+\delta$, Rubin instead takes
$r=\lceil\eps^{-\eta}\rceil$ for small $\eta>0$ and recurses on a denser
family when exceptions dominate.

Rubin traces the large power of $d$ to
a semialgebraic Tur\'an theorem. It extracts complete products for
relations given by polynomial inequalities, here on facets encoded by
their $d$ vertices in $\R^{d^2}$.

For comparison, let $\rho=m/A$ be the average weight in \cref{thm:product}.
Take $r$ a large constant times $\rho^{-(d^4+d)}$ and suppose each class has size at least $r$.
Rubin~\cite[Theorems~2.6 and~5.1]{Rubin24} partitions each into at
most $r$ parts. All but $O_d(r^{q-1/(d^4+d)})$ products of parts are
good. Each has size $O_d(A/r^q)$, so the exceptions carry at most
half the weight. Averaging once gives $\Omega_d(A\rho^{1+(d^4+d)q})$
in one good box. Rubin also treats smaller classes by singletons. Our
$A\rho^q$ bound applies at all sizes.

\subsection{The two interval selections}

In the plane, Aronov et al.~\cite{ACEGSW91} reduced triangle overlap to
one-dimensional interval selection. Nivasch and
Sharir~\cite[Section~2]{NS09} pair triangles sharing a base and select
intervals twice, first among projections of segments joining opposite
vertices and then on a vertical line. The first selection is weighted and
loses a factor $\log n$. The second is unweighted but quadratic, so the
loss becomes $\log^2n$. The details follow.

In the proof of Nivasch and Sharir~\cite[Sections~2 and~3]{NS09},
suppose $m\ge2n^2$, since otherwise the cubic term is bounded.
Choose a generic horizontal direction and call the edge of longest
horizontal projection the \emph{base} of a triangle.

\emph{The weighted selection.}
Bases of multiplicity below $m/n^2$ account for fewer than half the
triangles. Since $\sum_{j\ge1}2^{-j}=1$, for some $j\ge1$ at least $m/2^{j+1}$
triangles have bases of multiplicity between
\begin{align*}
 4^{j-1}\frac m{n^2}\qquad\text{and}\qquad 4^j\frac m{n^2}.
\end{align*}
Pair triangles $abc,abd$ with such a base $ab$. This gives
$\Omega(2^jm^2/n^2)$ horizontal projections of $cd$, counted with
multiplicity. The weighted interval lemma keeps intervals with a common
interior point. If they have total weight $l$ and $s$ distinct endpoints, then
\begin{align*}
 \frac ls=\Omega\Big(\frac{2^jm^2}{n^3\log n}\Big).
\end{align*}

\emph{The unweighted selection.}
A generic vertical line through the common overlap separates $c,d$ and hence
$a,b$. Label $a,c$ on the left. The segment between the crossings with $ad$
and $bc$ lies in the union of the two triangles. Each crossing determines
its edge by genericity, and the leftmost and rightmost of the four vertices
recover the base. The $l$ segments are therefore distinct. Each endpoint uses
one of $s$ possible vertices $c,d$ and one of $n$ base vertices. Unweighted
interval selection gives overlap of order at least
\begin{align*}
 \Big(\frac l{ns}\Big)^2\gtrsim\frac{4^j m^4}{n^8\log^2 n}.
\end{align*}
A triangle belongs to at most $4^jm/n^2$ pairs. Dividing by this number gives
$\Omega(m^3/(n^6\log^2n))$, so the first logarithmic loss is squared.

Both interval lemmas give interior
overlap~\cite[Lemmas~2 and~3]{NS09}, so the final point can avoid
all triangle edges on the line.

\subsection{Other families of triangles}

A different question fixes the point set before the family is chosen.
For $m=\Omega(n^2)$ and any planar set in general position,
Eppstein~\cite[Theorem~3]{Epp93} gave a choice with maximum open depth
$O(m^2/n^3)$. The sparse configurations there of
open triangles also achieve order $1+m/n$ for $m\le n^2/3-Cn$
with sufficiently large $C$~\cite[Theorem~2]{Epp93}. In \cref{thm:closed}
we can choose the point set as well as the family.

For the family of \emph{all} triangles with no input point inside,
Fabila-Monroy et al.~\cite[Theorem~1]{FHPV24} construct examples with
$m=\Theta(n^{3-\alpha})$ and open depth $O(m^2/n^3)$ for $0\le\alpha\le1$.
In convex position every triangle is empty. We may select a subfamily.

For $m\ge 2n^2$ triangles on $n$ points in general position in
three-space, Dey and Edelsbrunner~\cite[Theorem~(2.1)]{DE94}
found an edge crossing $\Omega(m^3/n^6)$ of them. Under generic
orthogonal projection a planar point lifts to a perpendicular line.
An arbitrary stabbing edge need not project to a point
(see Bukh et al.~\cite[Section~6.2]{BMN10}).

\subsection{Variants of colorful selection}

For equal classes Pach~\cite{Pach98} found a good box retaining a
constant fraction of each class.

B\'ar\'any and Valtr~\cite[Theorem~2 and Section~4.3]{BV98} use their
same-type lemma in a proof of Pach's result. It retains a constant
fraction of each class so that the sign of each oriented simplex,
given by its vertex determinant in homogeneous coordinates, is fixed.
In \cref{lem:signs} we cover \emph{all} choices and bound a sum of
powers of the product sizes.

Karasev et al.~\cite[Theorem~5]{KKPPT15} extend Pach's theorem to Borel
probability measures on $\R^d$, allowing positive mass at individual
points and counting closed simplices, while for independent points drawn
from $d+1$ absolutely continuous laws Karasev~\cite[Theorem~1]{Kar12}
gives a point covered with probability bounded below in terms of $d$.

Glue the colorful simplices along shared faces and map the resulting
complex continuously to $\R^d$. A good box now needs a point in all
its images. Even at full density, B\'ar\'any et al.~\cite{BMNT18} rule
out a constant fraction on each side for $d\ge2$. For class size $N$ the guaranteed minimum side
size is $O_d((\log N)^{1/(d-1)})$ by Bukh and Hubard~\cite[Theorem~2]{BH20}.

Fox, Pach and Suk~\cite[Theorems~1.1 and~1.6]{FPS16} gave quantitative
side bounds for closed simplices and a complete-product theorem for
dense families defined by boundedly many polynomial inequalities of
bounded degree, and Tidor and Yu~\cite{TY24} sharpened the partition
bounds. Our family $\F$ is arbitrary.

Holmsen and Hubard~\cite[Theorem~12 and pp.~11, 13]{HH26} study
maps into $\R^d$ from a finite family of simplices glued along common
faces. The maps are affine on each simplex after subdivision and
satisfy genericity and bounded multiplicity conditions.
In particular, disjoint faces $F$ with $\sum_F(d-\dim F)=d$ have
only isolated common image points, at most a fixed number.
At density $\eps$ they report, without details, an overlap fraction
of order at least $\eps^{(4d-1)^{d+1}}$ among the \emph{present}
$d$-faces. Our affine bound on this fraction is $\Omega_d(\eps^d)$.

\PaperPrintBibliography

\section*{AI methodology and background}

In late August 2026, we began studying how to construct planar Voronoi
diagrams from presorted coordinates.
We then turned to higher-order Voronoi diagrams.
Counting vertices on a given level in an arrangement of planes led us to the
three-dimensional $k$-set problem, and our search for bounds in higher
dimensions brought us to the second selection lemma. We took
Rubin's partition argument~\cite{Rubin24} as our starting point.

We began the broader project with GPT~5.5 Sol and GPT~5.6 Sol (OpenAI).
Over its course we also used GPT~6 Astra and GPT~6.2 Astra (OpenAI) and
Claude Fable~5, 5.1 and~5.2 and Claude Opus~5 and~5.5 (Anthropic).

GPT~6.3 Astra (OpenAI) was our primary model for this paper.
We used it to review the literature, develop and check proofs,
run computational experiments, and prepare the manuscript.
We used Claude Opus~5.6 (Anthropic) to check the proofs and revise the
exposition. The authors take full responsibility for the contents of this
paper.

\PaperEndMatter

\end{document}